\PassOptionsToPackage{hyphens}{url}
\documentclass[aps,pre,reprint,floatfix]{revtex4-2}
\usepackage{amsmath}
\usepackage{xcolor}
\usepackage{graphicx}
\usepackage{txfonts}
\usepackage{enumitem,amssymb}
\definecolor{neiTeal}{HTML}{007F86}

\usepackage[T1]{fontenc}
\usepackage{CJK}
\newcommand{\kofont}{\CJKfamily{mj}}
\usepackage{booktabs}
\usepackage{hyperref}
\hypersetup{colorlinks=true,linkcolor=blue!55!black,citecolor=blue!55!black,urlcolor=blue!55!black}
\usepackage{rotating} % for rotating tables
\usepackage{multirow} % for multirow support

\newcommand{\ori}{\mkern2mu\raisebox{0.1ex}{\scalebox{1.0}{$\scriptstyle\circlearrowleft$}}}
\newcommand{\cnt}[2]{\makebox[1.1em][r]{#1}\,:\,\makebox[1.1em][l]{#2}}

\usepackage{tikz}
\usetikzlibrary{shapes.geometric, arrows.meta, positioning, calc}

\definecolor{cSocial}{HTML}{D45087}
\definecolor{cBrain}{HTML}{1F4E79}
\definecolor{cPower}{HTML}{6A5ACD}
\definecolor{cRetweet}{HTML}{E76F51}
\definecolor{cInteraction}{HTML}{B07AA1}
\definecolor{cBiological}{HTML}{4C9F70}
\definecolor{cCollaboration}{HTML}{E9C46A}
\definecolor{cWeb}{HTML}{8C6D31}
\definecolor{cChemistry}{HTML}{C94F7C}
\definecolor{cEcology}{HTML}{3D9970}
\definecolor{cTransportation}{HTML}{2A9D8F}
\definecolor{cEconomic}{HTML}{7F7F7F}
\definecolor{cInfrastructure}{HTML}{7FBF7B}
\definecolor{cTechnological}{HTML}{17557A}
\definecolor{cAsia}{HTML}{D55E00}
\definecolor{cAfrica}{HTML}{E69F00}
\definecolor{cEurope}{HTML}{0072B2}
\definecolor{cLatinAmerica}{HTML}{009E73}
\definecolor{cUS}{HTML}{CC79A7}
\definecolor{cRoadOther}{HTML}{666666}

\makeatletter
\newcommand{\@mkcache}[2]{%
  \@ifundefined{mkbox@#1}{%
    \expandafter\newsavebox\csname mkbox@#1\endcsname
    \global\expandafter\sbox\csname mkbox@#1\endcsname{#2}%
  }{}%
  \expandafter\usebox\csname mkbox@#1\endcsname
}
\newcommand{\mkcircle}[1]{\@mkcache{cir@#1}{\tikz[baseline=-0.6ex]\fill[#1] (0,0) circle (0.85ex);}}
\newcommand{\mksquare}[1]{\@mkcache{sq@#1}{\tikz[baseline=-0.6ex]\fill[#1] (-0.75ex,-0.75ex) rectangle (0.75ex,0.75ex);}}
\newcommand{\mkdiamond}[1]{\@mkcache{dia@#1}{\tikz[baseline=-0.6ex]\fill[#1] (0,1ex)--(0.8ex,0)--(0,-1ex)--(-0.8ex,0)--cycle;}}
\newcommand{\mkthindiamond}[1]{\@mkcache{tdia@#1}{\tikz[baseline=-0.6ex]\fill[#1] (0,1ex)--(0.45ex,0)--(0,-1ex)--(-0.45ex,0)--cycle;}}
\newcommand{\mkplus}[1]{\@mkcache{plus@#1}{\tikz[baseline=-0.6ex]\fill[#1] (-0.3ex,-1ex) rectangle (0.3ex,1ex) (-1ex,-0.3ex) rectangle (1ex,0.3ex);}}
\newcommand{\mkcross}[1]{\@mkcache{crs@#1}{\tikz[baseline=-0.6ex,rotate=45]\fill[#1] (-0.3ex,-1ex) rectangle (0.3ex,1ex) (-1ex,-0.3ex) rectangle (1ex,0.3ex);}}
\newcommand{\mkstar}[1]{\@mkcache{star@#1}{\tikz[baseline=-0.6ex]\node[star,star points=5,star point ratio=2.4,fill=#1,inner sep=0pt,minimum size=2.2ex]{};}}
\newcommand{\mkpoly}[3]{\@mkcache{poly@#1@#2@#3}{\tikz[baseline=-0.6ex]\node[regular polygon,regular polygon sides=#2,fill=#1,inner sep=0pt,minimum size=2.1ex,rotate=#3]{};}}
\makeatother 

\definecolor{ultramarine}{rgb}{0.25,0.3,1}

\definecolor{Upper_Statistical_Physicist_Green}{rgb}{0.13, 0.55, 0.13}

\begin{document}
\begin{CJK*}{UTF8}{}   % APS: leave the font argument empty

\title{The stress landscape behind the reproducibility of network embeddings}

\author{Gahyoun Gim ({\kofont 김가현})}

\author{Sang Hoon Lee ({\kofont 이상훈})}
\email[Contact author: ]{lshlj82@gnu.ac.kr}
\affiliation{Department of Physics, Gyeongsang National University, Jinju, 52828, Korea}

\begin{abstract}
Started from different random initial coordinates, stress minimization embeds the same network into many geometries, and the spread of the resulting pair distances, the network embedding inconsistency, is smaller in real networks than in their randomizations. The spread could arise from incomplete convergence, from a few distant minima, or from many nearby minima. For a large and diverse set of empirical networks, we find that incomplete convergence is not the source, that road networks behave as a few distant minima would, and that the other networks behave as many nearby minima would, with a stress landscape that is complex in the sense of disordered systems. The evidence comes from the Hessian of the stress: we group the terminal configurations by their Hessian spectra and measure how much of the variation in labeled pair distances these spectral classes explain, compared with degree-preserving and block-model randomizations. Road networks concentrate in a few spectral classes that organize their geometry. The other networks occupy many classes, in most cases more than their randomizations do, and these classes explain little of the geometric spread: local curvature varies widely across embeddings whose pair distances differ little. Resolved by modules, node pairs within a module scatter more than pairs in different modules. An embedding can thus be reproducible without its stress landscape being simple: reproducibility and the simplicity of the landscape are separate properties, and they have to be measured separately.
\end{abstract}

\maketitle

\section{Introduction}

Network embeddings represent the structure of a network~\cite{Newman2018, Barabasi2016} in a geometric space and support applications in visualization, navigation~\cite{Kleinberg2000,Boguna2009,PhysRevLett.108.128701,Lee2012PRE}, and learning~\cite{Cui2019,Perozzi2014,Grover2016}. Different runs of an embedding algorithm can produce different layouts of the same network~\cite{Schumacher2022}. This holds even for metric multidimensional scaling (MDS), whose minimization is deterministic: the layout is then a function of the initial coordinates alone, and different random initial coordinates lead to different layouts~\cite{deleeuw1977applications}. In community detection, such variability across runs has been used to study network stability, node flexibility, and the dependence of detected structure on resolution~\cite{Kim2015,Kim2019,Lee2021}. The variability of embeddings can be read in the same way, as information about the network and not only as a nuisance of the algorithm.

\begin{figure*}[!t]
\centering
\includegraphics[width=\textwidth]{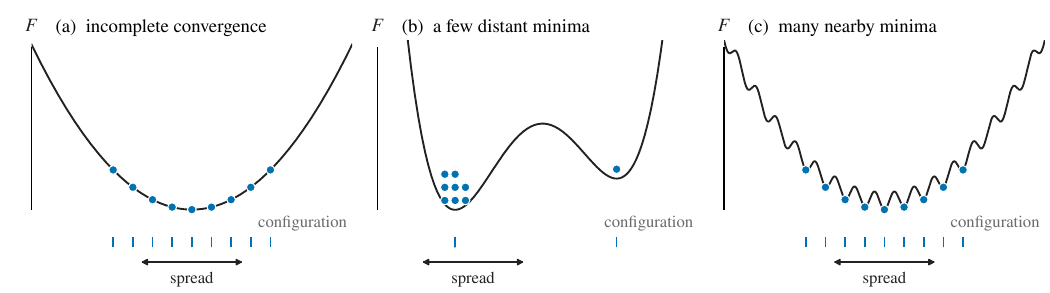}
\caption{Three possible origins of the spread of terminal configurations, drawn for a one-dimensional cartoon of the stress landscape $F$ [Eq.~\eqref{eq:stress}]. Dots are the terminal configurations of runs from different initial coordinates, and the ticks below repeat their positions. (a) Incomplete convergence: a single minimum, with runs that stop before reaching it. (b) A few distant minima, the lowest of which most runs reach. (c) Many nearby minima. The three sets of terminal configurations have the same spread (double arrow: one standard deviation on either side of the mean), so that the spread alone cannot tell the three cases apart. Our measurements exclude (a) in nearly all the networks tested and point to (b) for road networks and to (c) for the other networks (Sec.~\ref{sec:discussion}).}
\label{fig:explanations}
\end{figure*}

For embeddings obtained by stress minimization, Ref.~\cite{GimLee2026A} measures this variability by the network embedding inconsistency (NEI), the mean squared coefficient of variation of labeled pair distances over the configurations at which runs from independent random initial coordinates end, hereafter terminal configurations. Under a fixed relaxation protocol, it finds the NEI below the mean of the degree-preserving randomizations in nearly all of the non-road networks examined. A small NEI, however, does not reveal what kind of ensemble produces it. It does not by itself distinguish a residual of incomplete convergence, a few distant minima, and many nearby minima (Fig.~\ref{fig:explanations}), because the mean distance between two such configurations, or replicas, can take the same value for a few distant states and for many nearby ones. Deciding among these explanations requires information beyond the pair distances themselves.

With that information, we reach an answer that depends on the kind of network. Incomplete convergence is not the source of the spread in nearly all the networks in which we can test it. Road networks, whose edges have lengths in physical space, behave as a few distant minima would. The other networks behave as many nearby minima would: their stress landscape is complex in the sense of disordered systems, with terminal configurations that differ widely in curvature and yet lie close together in geometry. The remainder of this introduction describes the measurements that lead to this answer.

The required information comes from the physics of energy landscapes. The inherent-structure picture describes an energy landscape through the local minima reached by quenching from different initial configurations~\cite{Stillinger1982}. The frequency of reaching each minimum, the separations between minima, and their local curvatures characterize different aspects of the resulting ensemble. In athermal systems such as jammed packings, the occupancy is not the Boltzmann weight but a measure set by the initial distribution and the relaxation, which has been sampled directly~\cite{Xu2011, Martiniani2016}, and the curvature is controlled by the competition between the stiffness of the contacts and the stress they carry~\cite{Wyart2005}.

Stress minimization fits this picture, because its objective, the raw stress, can have different local minima depending on the starting point~\cite{deleeuw1977applications}. Previous work has compared and clustered the MDS solutions of multiple random starts based on geometric similarity to identify interpretable configurations~\cite{BorgMair2017} and developed algorithms for global optimization~\cite{Groenen1996}. We ask instead how the curvature of these solutions relates to their geometric spread across networks and network randomizations. The curvature has a direct mechanical meaning: every pair of nodes is joined by a spring whose rest length is the shortest-path distance between them. When these lengths admit no simultaneous realization in the embedding space, the minimum stress is positive, and the springs remain loaded at every minimum. This setting differs from a reference-structure elastic model~\cite{Tirion1996}, in which the reference configuration realizes the prescribed lengths.

\begin{figure}[!t]
\centering
\includegraphics[width=0.95\columnwidth]{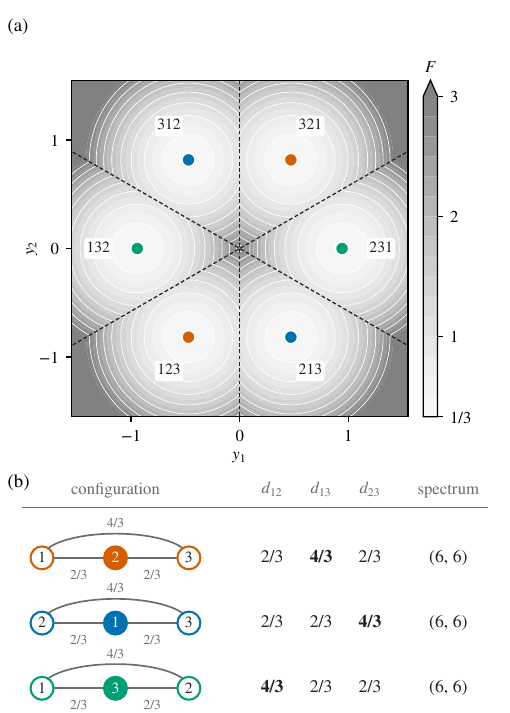}
\caption{The triangle $K_3$ embedded in one dimension ($p=1$, with unit shortest-path distances, $d^{\rm G}_{ij}=1$ for every node pair). (a) Stress $F$ [Eq.~\eqref{eq:stress}] on the plane of configurations orthogonal to translation, with the orthonormal coordinates $y_1=(x_1-x_2)/\sqrt2$ and $y_2=(x_1+x_2-2x_3)/\sqrt6$. Dashed lines mark the collisions $x_i=x_j$, which separate six ordering sectors; each sector holds one minimum, where $F=1/3$, labeled by the order of the nodes along the line. Two minima related by the reflection $X\to-X$ have the same color and the same pair distances. (b) The three labeled minima, one for each choice of the middle node, with their pair distances and projected Hessian spectra; the arc is the spring between the two end nodes. The spectra are identical, whereas each pair distance takes two values (Appendix~\ref{sec:multistab}).}
\label{fig:k3}
\end{figure}

We measure the curvature by the Hessian of the stress at each terminal configuration and group the terminal configurations into spectral classes by the lower end of their normalized Hessian spectra. Three observables then distinguish the possible sources of the spread: the residual displacement expected from finite stopping, the occupancy of the spectral classes, and the distances between terminal configurations assigned to those classes. A spectral class, however, need not be a single state. The triangle in one dimension shows why both geometry and curvature matter: equal sampling of its three labeled minima gives a nonzero NEI, although the three Hessian spectra are identical (Fig.~\ref{fig:k3}). In addition to counting the classes, we therefore measure how much of the geometric variance the spectral partition explains.
Two further resolutions complement this classification. At the level of a single terminal configuration, we examine the compression of the springs and the participation number of the softest mode. At the level of modules, the groups of nodes that the network literature also calls communities~\cite{Porter2009,Fortunato2010,FortunatoNewman2022}, we ask how much of the measured variance is attributable to intra- and inter-module pairs. For this purpose, we distinguish distances inside and between the fitted blocks of the stochastic block model (SBM)~\cite{Holland1983} and of its degree-corrected variant (DC-SBM)~\cite{Karrer2011,Peixoto2014} and compare spectral classes with discrete module orientation states.

In more detail, in more than half of the non-road networks, every sampled terminal configuration occupies its own spectral class at fine resolution, and at coarser resolution the classes account for little of the geometric spread after adjustment for class sizes. Road networks, by contrast, concentrate in a few spectral classes that organize their geometry. In most of the non-road networks with nontrivial plain and degree-corrected block partitions, intra-module scatter is smaller than the corresponding block-model baseline for both the SBM and the DC-SBM. The fraction of scatter carried by intra-module pairs and the agreement between orientation and spectral classes test different aspects of this comparison.

This paper is organized as follows. In Sec.~\ref{sec:method}, we define the geometric and spectral observables and specify the tests of the candidate explanations. In Sec.~\ref{sec:results}, we present the empirical results, from the convergence residual and the census of spectral classes to the comparison with matched null models and the module-resolved scatter. In Sec.~\ref{sec:discussion}, we summarize the work and give an outlook. The appendices list the networks, give the mechanical correspondence and the technical details, and work out an example of distinct minima with identical spectra.

\section{Methods}
\label{sec:method}

We define each observable for terminal configurations sampled under one initialization and relaxation protocol $\Pi$. We first specify the networks and their randomizations (Sec.~\ref{sec:data}), and then the stress, the ensemble of terminal configurations, and the NEI with the decompositions of its spread (Sec.~\ref{sec:landscape}). The spectral classes (Sec.~\ref{sec:basin}), the Hessian observables with the residual that estimates incomplete convergence (Sec.~\ref{sec:hessian}), and the module resolution (Sec.~\ref{sec:module}) follow, and Sec.~\ref{sec:readings} states the tests of the candidate explanations. Table~\ref{tab:observables} lists the main observables reported in Sec.~\ref{sec:results}. Appendices~\ref{app:ensemble} and~\ref{app:tech} collect the interpretation of the terminal ensemble, the mechanical correspondence, and the numerical details, and Appendix~\ref{sec:multistab} works out an example.

\begin{table}[!t]
\caption{Main observables reported in Sec.~\ref{sec:results}, with their defining equations, the schematic figures that illustrate them, and the sections of the results where they are reported.}
\label{tab:observables}
\centering\small
\begin{ruledtabular}
\begin{tabular}{lll}
observable & definition & section \\
\hline
network embedding inconsistency $\mathcal I$ & Eq.~\eqref{eq:I} & \ref{sec:nullcomp} \\
convergence residual $B/\mathcal I$ & Eq.~\eqref{eq:Bagg} & \ref{sec:linking} \\
effective number of classes $n_{\rm eff}/M$ & Eq.~\eqref{eq:neff}, Fig.~\ref{fig:measures}(a) & \ref{sec:basin-results}, \ref{sec:nullcomp} \\
between-class share $A(\varepsilon)$ & Eq.~\eqref{eq:adjusted}, Fig.~\ref{fig:measures}(b) & \ref{sec:basin-results} \\
compression proxy $\chi_{\rm proxy}$ & Eq.~\eqref{eq:chiproxy} & \ref{sec:hessian-results}, \ref{sec:nullcomp} \\
softest curvature $\lambda_1$, $\tilde\lambda_1$ & Eq.~\eqref{eq:lamtilde}, Fig.~\ref{fig:classes}(a) & \ref{sec:hessian-results}, \ref{sec:nullcomp} \\
participation number $\xi_1$ & Eq.~\eqref{eq:pn} & \ref{sec:hessian-results}, \ref{sec:nullcomp} \\
soft-mode fraction $f_{\rm soft}$ & Eq.~\eqref{eq:fsoft} & \ref{sec:nullcomp} \\
residual stress $F_\star/S_\Delta$ & Eq.~\eqref{eq:resstress} & \ref{sec:nullcomp} \\
module scatter $\mathcal I_{\rm intra}$, $\mathcal I_{\rm inter}$ & Eq.~\eqref{eq:pairsplit} & \ref{sec:module-results} \\
shell log ratio $\ell_{\rm sh}$ & Eq.~\eqref{eq:lsh} & \ref{sec:module-results} \\
orientation states $n_{\rm eff}{}^{\!\ori}$, $A^{\ori}$ & Eq.~\eqref{eq:neffor} & \ref{sec:module-results} \\
\end{tabular}
\end{ruledtabular}
\end{table}

\subsection{Networks and randomizations}
\label{sec:data}
The census, the same as in Ref.~\cite{GimLee2026A}, comprises 63 non-road networks from 14 categories~\cite{kim2018chile,batagelj2000some,nr,newman2006finding,rozemberczki2019gemsec,soc-hamsterster,massa2009bowling,opsahl2011anchorage,cho2014wormnet,bock2011network,kasthuri2015saturated,takemura2013visual,borgwardt2005protein,davis2011university,traud2012social,isella2011what,michalski2011matching,stehle2011high,eagle2006reality,watts1998collective,leskovec2010signed,adamic2005political}, 101 city street networks~\cite{PhysRevLett.108.128701}, and the Minnesota road network~\cite{nr}; Appendix~\ref{app:networks} lists them by category, with the markers used in the figures. As in Ref.~\cite{GimLee2026A}, shortest paths use unit edge lengths in 53 non-road networks and Minnesota, great-circle lengths in the 101 cities, line lengths in two Chilean grids, inverse edge weights in seven networks, and the recorded weight in one. These edge lengths, and hence any weights of the data, enter the analysis only through the shortest-path distances.

The connected degree-preserving null rewires the empirical network by double-edge switches~\cite{MaslovSneppen2002}. The size-and-density baseline, which we call ER-derived after the Erd\H{o}s--R\'enyi (ER) model~\cite{ErdosRenyi1959}, uses connected draws of $G(N,E)$, the uniform random network with $N$ nodes and $E$ edges, or, for sparse networks, giant components of larger draws approximately matched in node and edge counts. At equal edge counts, we permute the empirical edge lengths. For a smaller component edge count, we sample lengths without replacement. For a larger count, we retain all lengths and draw the excess with replacement. Shortest paths are recomputed after each randomization. For the non-road subset, we also use connected networks without self-loops or repeated edges that preserve the edge counts between the fitted blocks, with (DC-SBM) or without (SBM) the empirical degrees. Reference~\cite{GimLee2026A} reports the separate clustering-and-triangle-matched null.

The landscape comparison uses the median across up to $R=50$ null realizations, each with 50 starts. The empirical curvature and occupancy statistics use the first 50 starts, and empirical NEI in Table~\ref{tab:landnull} uses the mean over ten disjoint blocks of 50. The class-separation comparison uses the first empirical block and the mean of $R=5$ degree-preserving realizations. The module-scatter comparison uses five empirical blocks and five realizations per null. The main NEI comparison of Ref.~\cite{GimLee2026A} uses the null mean.

\subsection{Stress, terminal ensemble, and embedding inconsistency}
\label{sec:landscape}

For a connected network $G$ with $N$ nodes, let $d^{\rm G}_{ij}$ be the shortest-path distance between nodes $i$ and $j$. We place the nodes in a Euclidean space of embedding dimension $p$, node $i$ at $\mathbf x_i\in\mathbb R^p$, so that a configuration is $X=(\mathbf x_1,\dots,\mathbf x_N)\in\mathbb R^{Np}$; we use $p=2$ for all empirical networks. As energy we take the raw stress
\begin{equation}
F(X)=\sum_{i<j}\bigl[d_{ij}(X)-d_{ij}^{\rm G}\bigr]^2,\qquad d_{ij}(X)=\lVert\mathbf x_i-\mathbf x_j\rVert ,
\label{eq:stress}
\end{equation}
as in Ref.~\cite{GimLee2026A}, where $d_{ij}(X)$ is the Euclidean distance between nodes $i$ and $j$ in the configuration $X$, the embedded distance of the pair. We write $d_{ij}$ when the configuration is clear from the context. Metric MDS in general allows a separate weight for each term of this sum~\cite{borg2005modern}. We use unit weights for every node pair, joined by an edge or not, and therefore omit them from here on. Throughout, $Q=N(N-1)/2$ denotes the number of unordered node pairs.

Initial coordinates are drawn independently and uniformly from $[0,1]^p$. We run the scaling by majorizing a complicated function (SMACOF) algorithm~\cite{deleeuw1977applications,borg2005modern} for at most 500 iterations, stopping earlier if $(F_{k-1}-F_k)/\sum_{i<j}d_{ij,k}^2<10^{-10}$, where the index $k$ counts the iterations. The limited-memory Broyden--Fletcher--Goldfarb--Shanno (L-BFGS-B) quasi-Newton method~\cite{byrd1995limited,zhu1997algorithm} then uses $\mathrm{gtol}=10^{-12}$ and $\mathrm{ftol}=10^{-18}$. We write $F_\star$ for the stress at a stationary configuration and report the residual stress of a terminal configuration as the ratio
\begin{equation}
\frac{F_\star}{S_\Delta},\qquad S_\Delta=\sum_{i<j}\bigl(d_{ij}^{\rm G}\bigr)^2,
\label{eq:resstress}
\end{equation}
which is the stress in units of the summed squared shortest-path distances.

Let $\nu$ be the distribution of the initial coordinates and $\Phi_{G,\Pi}$ the deterministic map from an initial to a terminal configuration. The terminal distribution $\mu_{G,\Pi}$ is then the distribution of $\Phi_{G,\Pi}(X_0)$ for initial coordinates $X_0$ drawn from $\nu$, and, under one protocol, independent initial conditions yield independent terminal draws. We write $\langle\cdot\rangle$ and $\operatorname{Var}$ for the average and the variance over terminal configurations. Without an index, they are taken over the terminal distribution $\mu_{G,\Pi}$; the index $\gamma$ restricts them to a spectral class, and the index $a$ denotes the average over the $M$ sampled terminal configurations, as in the sample mean $\langle d_{ij}\rangle_a$. An overbar denotes an average over anything else, such as the modes of one configuration or the node pairs, and is defined where it appears. The only exception is the mean degree $\langle k\rangle$, the average over nodes of the number $k$ of neighbors of a node, which keeps its customary notation; it appears in Sec.~\ref{sec:hessian-results} as the horizontal axis of Figs.~\ref{fig:hessian_sm} and \ref{fig:hessian_sm_road}. The distribution $\mu_{G,\Pi}$ is the sampling measure of an algorithm and not a Boltzmann distribution; Appendix~\ref{app:ensemble} discusses this distinction and the relation between spectral classes and basins of attraction.

Our observable, introduced in Ref.~\cite{GimLee2026A}, measures how much the distance of each labeled node pair varies across terminal configurations. For each pair, we take the squared coefficient of variation of its distance over the terminal distribution, $r_{ij}$, and average it over all $Q$ node pairs:
\begin{align}
r_{ij} &= \frac{\operatorname{Var}d_{ij}}{\langle d_{ij}\rangle^2},
\label{eq:rij}\\
\mathcal I &= \frac1Q\sum_{i<j} r_{ij}.
\label{eq:I}
\end{align}
We call $\mathcal I$ of Eq.~\eqref{eq:I} the network embedding inconsistency (NEI). It is a pure number, and it is unchanged by rigid motions of the configurations, reflections included, and by a common rescaling of all distances, so the terminal configurations need not be aligned before it is computed. The NEI also equals half the mean squared distance between two replicas, measured in normalized pair distances: with $\boldsymbol\zeta$ the vector of the $Q$ normalized distances $\zeta_{ij}=d_{ij}/\langle d_{ij}\rangle$ and two terminal configurations $X^{(a)}$ and $X^{(b)}$ drawn independently from $\mu_{G,\Pi}$,
\begin{equation}
\mathcal I = \frac{1}{2Q}\,\bigl\langle\lVert \boldsymbol\zeta^{(a)}-\boldsymbol\zeta^{(b)} \rVert^2\bigr\rangle .
\label{eq:replica}
\end{equation}
Equation~\eqref{eq:replica} follows from $\langle(\zeta^{(a)}_{ij}-\zeta^{(b)}_{ij})^2\rangle=2\operatorname{Var}\zeta_{ij}$ for independent replicas. We assume $\langle d_{ij}\rangle>0$. A hat denotes the estimate of a quantity from the $M$ sampled terminal configurations, as in $\hat{\mathcal I}_M$; the estimators are given in Appendix~\ref{app:ensemble}. Below we partition terminal configurations by their spectra and measure the geometric variance associated with that partition.

For any partition $\{C_\gamma\}$ of configurations, with occupancies $P_\gamma=\mu_{G,\Pi}(C_\gamma)$ (estimated by $\hat P_\gamma=M_\gamma/M$, where $M_\gamma$ of the $M$ sampled terminal configurations fall in class $C_\gamma$), the law of total variance gives
\begin{align}
\mathcal I &= \mathcal I_{\rm between}+\mathcal I_{\rm within},
\label{eq:decomp}\\
\mathcal I_{\rm between} &= \frac{1}{2Q}\sum_{\gamma,\gamma'} P_\gamma P_{\gamma'}
\bigl\lVert \langle\boldsymbol\zeta\rangle_\gamma-\langle\boldsymbol\zeta\rangle_{\gamma'} \bigr\rVert^2 ,
\label{eq:between}\\
\mathcal I_{\rm within} &= \frac1Q\sum_{i<j}\sum_\gamma P_\gamma\,
\frac{\operatorname{Var}_\gamma d_{ij}}{\langle d_{ij}\rangle^2} ,
\label{eq:within}
\end{align}
where $\langle\zeta_{ij}\rangle_\gamma=\langle d_{ij}\rangle_\gamma/\langle d_{ij}\rangle$ is the class mean of the normalized distance, and $\langle\cdot\rangle_\gamma$ and $\operatorname{Var}_\gamma$ are the average and the variance within class $C_\gamma$. The between-class term $\mathcal I_{\rm between}$ is the spread of the class means around the overall mean, and the within-class term $\mathcal I_{\rm within}$ is the spread that remains inside the classes. The identity holds for any partition, and exactly for the empirical measure of a sample with $1/M$ normalization. The partition and the decomposition can therefore rest on different objects; below, classes are cut from Hessian spectra, whereas the decomposition uses pairwise distances. 

Two limiting partitions fix the extreme values of the decomposition. With a single class, $\mathcal I_{\rm between}=0$; with every terminal configuration in its own class, $\mathcal I_{\rm within}=0$ and $\mathcal I_{\rm between}/\mathcal I=1$ whenever $\mathcal I>0$. Both values follow from the partition alone, which is why the between-class share is adjusted for the number of classes in Eq.~\eqref{eq:adjusted}. The occupancies define the effective number of classes,
\begin{equation}
n_{\rm eff}=\Bigl(\sum_\gamma P_\gamma^2\Bigr)^{-1},
\label{eq:neff}
\end{equation}
the Hill number of order two~\cite{Hill1973}; its logarithm is the R\'enyi entropy of order two~\cite{Renyi1961} of the occupancies. It equals unity for a single class and the number of classes when they are equally occupied.

The separations can also be measured directly. Partitioning pairs of independently drawn replicas $(a,b)$ into those in the same class ($\gamma_a=\gamma_b$, with $\gamma_a$ the class of replica $a$) and in different classes, Eq.~\eqref{eq:replica} gives exactly
\begin{equation}
\mathcal I=\Bigl(1-\sum_\gamma P_\gamma^2\Bigr)\Delta_{\rm sep}+\Bigl(\sum_\gamma P_\gamma^2\Bigr)\Delta_{\rm within},
\label{eq:sepwithin}
\end{equation}
\begin{equation}
\Delta_{\rm sep}=\frac{1}{2Q}\,\bigl\langle\lVert\boldsymbol\zeta^{(a)}-\boldsymbol\zeta^{(b)}\rVert^2\bigr\rangle_{\gamma_a\ne\gamma_b},
\label{eq:dsep}
\end{equation}
where the average runs over replica pairs in different classes, and $\Delta_{\rm within}$ is the same average over pairs with $\gamma_a=\gamma_b$.
Since $\Delta_{\rm within}\ge0$, Eq.~\eqref{eq:sepwithin} gives the exact bound $\Delta_{\rm sep}\le\mathcal I/(1-n_{\rm eff}^{-1})$, so that a small $\mathcal I$ with a large $n_{\rm eff}$ bounds the separation from above. The contrast $\Delta_{\rm sep}/\Delta_{\rm within}$ measures how distinct the classes are from their own internal spread.

\subsection{Spectral classes}
\label{sec:basin}

We group terminal configurations by their Hessian spectra so that two terminal configurations fall into the same class when the landscape has the same curvature around them. At a terminal configuration $X^{(a)}$, we project the Hessian $H$ of $F$ (Sec.~\ref{sec:hessian}) onto the tangent space orthogonal to the rigid motions. With $q$ the number of independent rigid motions, $p$ translations and $p(p-1)/2$ rotations, this space has $n=Np-q$ dimensions ($q=3$ and $n=2N-3$ for $p=2$). The projection gives the projected Hessian $H_\perp$ of Eq.~\eqref{eq:deflate}, and we compute all its eigenvalues by dense symmetric diagonalization in double precision. We sort them in ascending order, $\lambda_1\le\cdots\le\lambda_n$, so that $\lambda_1$ belongs to the softest mode. Each eigenvalue is the curvature of the stress along its mode: a displacement of small amplitude $a$ along the unit eigenvector of mode $m$ raises $F$ by $\lambda_ma^2/2$. A small eigenvalue thus marks a soft mode, a large one a stiff mode, and a negative one a direction along which $F$ decreases. We normalize them by the mean positive eigenvalue,
\begin{equation}
\tilde\lambda_m=\frac{\lambda_m}{\bar\lambda_+},\qquad
\bar\lambda_+=\frac1{n_+}\sum_{\lambda_m>0}\lambda_m,
\label{eq:lamtilde}
\end{equation}
where $n_+$ is the number of positive eigenvalues; the normalization is defined for $n_+>0$, and the same $\bar\lambda_+$ enters the soft-mode fraction of Sec.~\ref{sec:hessian}. From the $n_{\rm s}=\min(64,n)$ softest modes we define the spectral distance
\begin{equation}
D_{\rm spec}(a,b)=\sqrt{\frac1{n_{\rm s}}\sum_{m=1}^{n_{\rm s}}\bigl(\log_{10}\tilde\lambda^{(a)}_m-\log_{10}\tilde\lambda^{(b)}_m\bigr)^2}\,,
\label{eq:dspec}
\end{equation}
with nonpositive $\tilde\lambda$ set to $10^{-12}$. The floor erases the sign and size of nonpositive eigenvalues, so $D_{\rm spec}$ is a pseudometric under this convention and not a stability test. The restriction to the softest modes is likewise a convention. A fixed number of modes gives $D_{\rm spec}$ the same meaning for networks of different sizes, and the soft end of the spectrum is where the low-curvature directions of the landscape lie. The value 64 itself is a choice that we have not varied. Spectra are invariant under translations, rotations, and reflections and under a simultaneous relabeling of the nodes in the coordinates and in the metric $d^{\rm G}$. In particular, two terminal configurations related by an automorphism of the metric, which permutes the node coordinates while keeping $F$ fixed, have $D_{\rm spec}=0$.

\begin{figure}[!t]
\centering
\includegraphics[width=0.95\columnwidth]{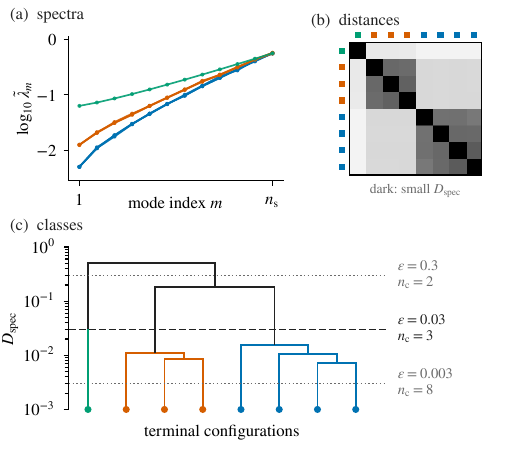}
\caption{Classification of terminal configurations by their Hessian spectra, drawn for eight terminal configurations with synthetic spectra. (a) Normalized eigenvalues $\tilde\lambda_m$ of the $n_{\rm s}$ softest modes [Eq.~\eqref{eq:lamtilde}], one line for each terminal configuration. (b) Spectral distances $D_{\rm spec}$ [Eq.~\eqref{eq:dspec}] between all pairs of terminal configurations, on a logarithmic gray scale. (c) Complete-linkage tree built from these distances; each link is drawn at the largest $D_{\rm spec}$ between the configurations that it joins. Cutting the tree at the resolution $\varepsilon$ (dashed line) gives the spectral classes, which the colors show in all panels. The dotted lines mark a finer and a coarser cut, with the number of classes $n_{\rm c}$ beside each line.}
\label{fig:classes}
\end{figure}

\begin{figure}[!t]
\centering
\includegraphics[width=0.95\columnwidth]{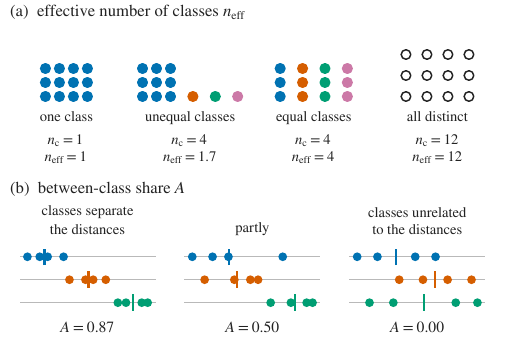}
\caption{The two measures of the spectral classes, drawn for twelve terminal configurations. (a) Effective number of classes $n_{\rm eff}$ [Eq.~\eqref{eq:neff}]. Each disk is a terminal configuration, and each color is a class; open disks are classes of a single configuration. The two cases in the middle have the same number of classes $n_{\rm c}$ and differ in how evenly the classes are occupied. (b) Size-adjusted between-class share $A$ [Eq.~\eqref{eq:adjusted}], for the embedded distance $d_{ij}$ between one pair of nodes, which takes a different value in each terminal configuration. The horizontal axis is this distance, and the same twelve values are grouped into three classes of four in three ways. Each row, with its color, is a class; the disks on it are the distances in the four terminal configurations of that class, and the vertical bar is their mean. The share $A$ of a network combines all node pairs in this way [Eq.~\eqref{eq:decomp}]. In both panels, the left-hand cases are the signature of a few distant minima and the right-hand cases that of many nearby minima (Table~\ref{tab:tests}). The values of $n_{\rm eff}$ and $A$ are computed from what is drawn.}
\label{fig:measures}
\end{figure}

We cluster terminal configurations using complete linkage on $D_{\rm spec}$ and cut the tree at the resolution $\varepsilon$ (Fig.~\ref{fig:classes}). Terminal configurations in the same class then have $D_{\rm spec}\le\varepsilon$. Like $D_{\rm spec}$, the resolution is a difference of base-10 logarithms and hence a pure number: $\varepsilon=0.03$ corresponds to eigenvalues that agree within a factor of $10^{0.03}\approx1.07$ in the root-mean-square sense. If there are $n_{\rm c}$ observed classes with frequencies $\hat P_\gamma=M_\gamma/M$, their effective number is $\hat n_{\rm eff}=(\sum_\gamma\hat P_\gamma^2)^{-1}$. It lies between 1 and $M$, attaining $M$ when each sampled terminal configuration forms its own class [Fig.~\ref{fig:measures}(a)]. We report the ratio $\hat n_{\rm eff}/M$, the effective number of classes per sampled terminal configuration, which lies between $1/M$, for a single class, and unity. At fine resolution, finite stopping can separate terminal configurations near one minimum. Coarser cuts can merge geometrically distinct states. We examine the full range $10^{-3}\le\varepsilon\le0.3$ and use $\varepsilon=0.03$ for tables and null comparisons.

\begin{figure}[!t]
\centering
\includegraphics[width=0.95\columnwidth]{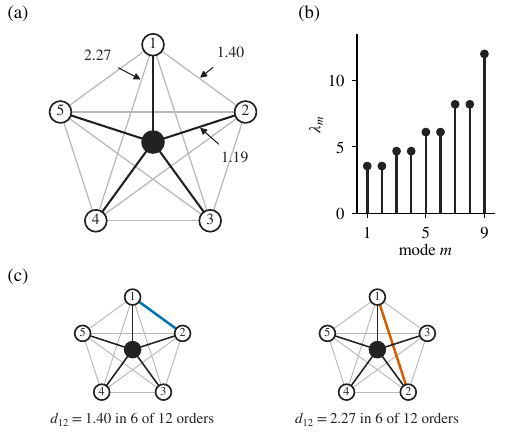}
\caption{The star $K_{1,5}$ embedded in two dimensions. (a) The terminal configuration: the hub at the center of a regular pentagon of leaves. Black lines are the five edges, and gray lines are the springs between leaves, whose rest length is 2; each number gives the length of the line that its arrow points to. Every terminal configuration has this shape, with $F=2.33$. (b) The Hessian spectrum: the eigenvalues $\lambda_1\le\cdots\le\lambda_9$ of the projected Hessian $H_\perp$ [Eq.~\eqref{eq:deflate}], in ascending order. The six nodes have $Np=12$ coordinates, and removing the $q=3$ rigid motions leaves $n=9$ modes; the equal pairs reflect the fivefold symmetry of the pentagon. All terminal configurations have this spectrum, because they differ only by a permutation of the leaves. (c) Two of the $(5-1)!/2=12$ cyclic orders of the leaves, counted up to rotation and reflection, with leaf 1 drawn on top. Leaves 1 and 2 (thick line) are adjacent on the pentagon in six of the twelve orders (left: blue, $d_{12}=1.40$) and nonadjacent in the other six (right: orange, $d_{12}=2.27$); the same holds for every pair of leaves. Equal occupancy of the twelve orders gives $\mathcal I=0.037$ within a single spectral class.}
\label{fig:star}
\end{figure}

A spectral class is not a minimum. For the star $K_{1,5}$ at $p=2$ (Fig.~\ref{fig:star}), 60 relaxations give terminal configurations with the same $F$ and $D_{\rm spec}\le2\times10^{-9}$, hence a single class. The labeled configurations, counted up to translations, rotations, and reflections, are nevertheless the $(5-1)!/2=12$ cyclic orders of the leaves, and $\mathcal I=0.037$, all of it within-class. The triangle on a line (Fig.~\ref{fig:k3}), worked out in Appendix~\ref{sec:multistab}, gives the same picture with exact minima: its three labeled minima have identical spectra, yet $\mathcal I=1/8$. Beyond automorphism images, a spectrum can also merge noncongruent isospectral states, so we discuss basin occupancy only for states that pass a separate pair-distance identity check and the minimum certification of Appendix~\ref{app:tech}.

To ask how much of the geometric spread the classes organize, we define for $n_{\rm c}(\varepsilon)$ classes the size-adjusted between-class share
\begin{equation}
A(\varepsilon)=\frac{\mathcal I_{\rm between}/\mathcal I-\beta}{1-\beta},\qquad
\beta=\frac{n_{\rm c}-1}{M-1},\qquad 1<n_{\rm c}<M .
\label{eq:adjusted}
\end{equation}
For a random assignment of terminal configurations to classes of the same size, $\mathcal I_{\rm between}/\mathcal I$ equals $\beta$ on average. The value $A=0$ thus marks agreement with this random grouping, and $A=1$ marks vanishing within-class spread [Fig.~\ref{fig:measures}(b)]. A vanishing $A$ does not imply that geometry and spectrum are independent, and $A$ can be negative. We do not use $A$ for $n_{\rm c}=1$, $n_{\rm c}=M$, or $\mathcal I=0$.

\subsection{Hessian observables and convergence residual}
\label{sec:hessian}\label{sec:conv-method}

The Hessian serves three purposes in this study. Its spectrum is the label by which we group terminal configurations (Sec.~\ref{sec:basin}). It also tells how freely a terminal configuration can deform: the soft modes are the directions along which a configuration changes at little cost in stress, and they are therefore the natural candidates for the directions along which terminal configurations differ. Finally, the softest curvature limits the displacement that incomplete convergence can leave behind, which is the basis of the convergence test at the end of this section. For these reasons, we record how soft the softest mode is, how many nodes it involves, how many modes are soft, and how strongly the node pairs are compressed, since compression is what makes modes soft.

\begin{figure}[!t]
\centering
\includegraphics[width=0.95\columnwidth]{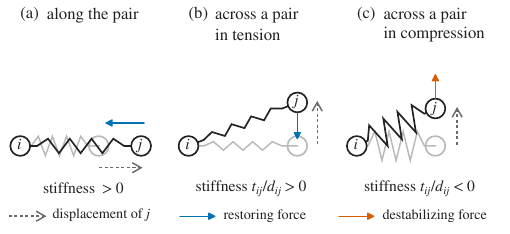}
\caption{Contribution of one pair $(i,j)$ to the Hessian [Eq.~\eqref{eq:Kij}]. Gray: the pair before node $j$ is displaced. Dashed arrows: the displacement of node $j$. Solid arrows: the force on node $j$ that the displacement produces, restoring (blue) or destabilizing (orange). The label below each panel gives the stiffness of the pair for that displacement, the force per unit displacement. (a) A displacement along the pair is always resisted, with stiffness 2. (b) A displacement across a pair in tension ($d_{ij}>d^{\rm G}_{ij}$, $t_{ij}>0$) is resisted, as for a taut string. (c) A displacement across a pair in compression ($d_{ij}<d^{\rm G}_{ij}$, $t_{ij}<0$) is amplified; only such pairs can produce a negative mode.}
\label{fig:pairblock}
\end{figure}

We now construct the Hessian of the stress at a terminal configuration. For $d_{ij}>0$, let $\mathbf u_{ij}=(\mathbf x_i-\mathbf x_j)/d_{ij}$ be the unit vector along the pair and $t_{ij}=2(d_{ij}-d_{ij}^{\rm G})$. Table~\ref{tab:sizes} lists the sizes of the main vectors and matrices used below, together with the number of each in one configuration. The Hessian $H$ is assembled from the pair blocks
\begin{align}
K_{ij} &= 2\,\mathbf u_{ij}\mathbf u_{ij}^{\mathsf T}
+\frac{t_{ij}}{d_{ij}}\bigl(I_p-\mathbf u_{ij}\mathbf u_{ij}^{\mathsf T}\bigr),
\label{eq:Kij}\\
H_{ii} &= \sum_{j\ne i}K_{ij},\qquad H_{ij}=-K_{ij}\quad (i\ne j).
\label{eq:Hblock}
\end{align}
where $I_p$ is the $p\times p$ identity matrix; here and below, the index of $I$ gives the dimension of the identity matrix. The outer product $\mathbf u_{ij}\mathbf u_{ij}^{\mathsf T}$ is the projector onto the direction of the pair, and $I_p-\mathbf u_{ij}\mathbf u_{ij}^{\mathsf T}$ projects onto the directions across it. The first term is the longitudinal stiffness of the pair, and the second is the transverse curvature produced by its residual tension ($t_{ij}>0$) or compression ($t_{ij}<0$), as Fig.~\ref{fig:pairblock} illustrates. Each pair contributes $K_{ij}$ to the diagonal blocks of both its nodes and $-K_{ij}$ to the two blocks that couple them, so every block row of $H$ sums to zero, as in a graph Laplacian with $p\times p$ blocks in place of scalar edge weights. A negative mode requires compressed pairs, although compression alone does not make a configuration unstable (Appendix~\ref{app:tech}).

Rigid motions leave all pair distances unchanged, and we remove them from the Hessian. With $Z$ the matrix whose orthonormal columns span the directions orthogonal to the rigid motions, the projected Hessian is
\begin{equation}
H_\perp = Z^{\mathsf T}HZ .
\label{eq:deflate}
\end{equation}
Its $n$ eigenvalues are those of Sec.~\ref{sec:basin}, and Appendix~\ref{app:tech} describes their computation. The normalized eigenvalues $\tilde\lambda_m$ of Eq.~\eqref{eq:lamtilde} measure the relative softness of modes within one terminal configuration and not the absolute stiffness, so we report $\lambda_1$ and $\tilde\lambda_1$ side by side.

\begin{table}[!t]
\caption{Sizes of the main vectors and matrices of Sec.~\ref{sec:hessian}, for $N$ nodes in $p$ dimensions, with $Q=N(N-1)/2$ node pairs, $q$ rigid motions, and $n=Np-q$ nonrigid modes. The size is that of a single object, and the count is the number of such objects in one configuration: one for each node or node pair. Vectors are column vectors.}
\label{tab:sizes}
\centering\small
\begin{ruledtabular}
\begin{tabular}{llll}
symbol & size & count & meaning \\
\hline
$\mathbf x_i$ & $p$ & $N$ & position of node $i$ \\
$X$ & $Np$ & 1 & configuration of all nodes \\
$\mathbf u_{ij}$ & $p$ & $Q$ & unit vector along pair $(i,j)$ \\
$K_{ij}$ & $p\times p$ & $Q$ & pair block [Eq.~\eqref{eq:Kij}] \\
$H$ & $Np\times Np$ & 1 & Hessian, with $p\times p$ blocks $H_{ij}$ \\
$\mathbf b_{ij}$ & $Np$ & $Q$ & gradient of the distance $d_{ij}$ \\
$Z$ & $Np\times n$ & 1 & basis of the nonrigid directions \\
$H_\perp$ & $n\times n$ & 1 & projected Hessian [Eq.~\eqref{eq:deflate}] \\
\end{tabular}
\end{ruledtabular}
\end{table}

The spectrum also carries the compression of the pairs, which we measure for two reasons. Compressed pairs are the only source of soft and negative modes [Eq.~\eqref{eq:Kij}], and their compression measures the frustration of the embedding, namely how far the shortest-path distances are from being realizable in the plane. Compression is therefore the variable against which we compare real and randomized networks in Sec.~\ref{sec:nullcomp}. With $\overline{d^{\rm G}/d}$ the mean of $d^{\rm G}_{ij}/d_{ij}$ over node pairs, we call $\chi=\overline{d^{\rm G}/d}-1$ the signed mean compression; it is positive when the pairs are, on average, shorter than their shortest-path distances. We measure it by the compression proxy
\begin{equation}
\chi_{\rm proxy}=1-\frac{n\bar\lambda_+}{4Q},
\label{eq:chiproxy}
\end{equation}
which is computed from the spectrum alone and equals $\chi$ at a stationary configuration with a strictly positive projected Hessian (Appendix~\ref{app:tech}). We use the proxy because it is the quantity that sets the scale $\bar\lambda_+$ of the normalized spectrum [Eq.~\eqref{eq:lamtilde}]; Sec.~\ref{sec:hessian-results} shows that it agrees with $\chi$ to within $2\times10^{-11}$ wherever no negative mode is detected. For $p=2$, the trace of the Hessian is $4Q(1-\chi)$ [Eq.~\eqref{eq:trace}]. The compression $\chi$ is thus the fraction of the mean curvature that the compressed pairs remove, relative to a network of relaxed springs: the mean curvature is that of relaxed springs at $\chi=0$ and vanishes as $\chi$ approaches unity.

The node content of a mode is read from the orthonormal modes $\mathbf v_m=Z\mathbf y_m$ lifted from the eigenvectors $\mathbf y_m$ of $H_\perp$: 
\begin{align}
\pi^{(m)}_i &= \lVert\mathbf v_{m,i}\rVert^2,
\label{eq:pi}\\
\xi_m &= \biggl[\sum_i\bigl(\pi^{(m)}_i\bigr)^2\biggr]^{-1}.
\label{eq:pn}
\end{align}
where $\mathbf v_{m,i}$ collects the $p$ components of $\mathbf v_m$ at node $i$. The node weights $\pi^{(m)}_i$ sum to unity over nodes. The participation number $\xi_m$ lies between 1 and $N$~\cite{BellDean1970} and is distinct from the participation ratio $\xi_m/N$; it counts the nodes that effectively take part in mode $m$, and thereby tells whether the mode is a local rearrangement of a few nodes or a collective deformation of the network. Its inverse, $\sum_i(\pi^{(m)}_i)^2$, is the inverse participation ratio. The participation number is thus the same function of the node weights $\pi^{(m)}_i$ as the effective number of classes $n_{\rm eff}$ of Eq.~\eqref{eq:neff} is of the class occupancies, a Hill number of order two. Since the eigenvalues are in ascending order, $\xi_1$ is the participation number of the softest mode, the one we report in Sec.~\ref{sec:hessian-results}.
We count a projected mode as negative if $\lambda_m<-10^{-10}\max_{m'}|\lambda_{m'}|$, a tolerance that separates negative eigenvalues from the rounding errors of double-precision arithmetic. Because the softest mode alone can be exceptional, we also measure how much of the spectrum is soft. The soft-mode fraction is
\begin{equation}
f_{\rm soft}=\frac1n\,\bigl|\{m:\lambda_m<0.1\bar\lambda_+\}\bigr|,
\label{eq:fsoft}
\end{equation}
the fraction of the $n$ modes whose eigenvalues lie below one tenth of the mean positive eigenvalue, negative modes included. The factor of one tenth is a convention that we have not varied; it sets what is called soft, so that $f_{\rm soft}$ is meaningful in comparisons at this fixed threshold and not as an absolute number. The criterion for a strict local minimum is given in Appendix~\ref{app:tech}.

The same Hessian yields an estimate of the spread that incomplete convergence would produce. If a terminal configuration $a$ is a slightly displaced copy of a minimum, the quadratic model of the stress gives its energy above that minimum, $\Delta F_a=\tfrac12\mathbf g_\perp^{\mathsf T}H_\perp^{-1}\mathbf g_\perp$, where $\mathbf g_\perp=Z^{\mathsf T}\nabla F$ is the gradient projected onto the nonrigid directions. The same model bounds the change of each pair distance by $(\delta d_{ij})^2\le2\Delta F_a\kappa_{ij}$, where $\kappa_{ij}=\mathbf b_{ij}^{\mathsf T}ZH_\perp^{-1}Z^{\mathsf T}\mathbf b_{ij}$ is the pair compliance and $\mathbf b_{ij}=\partial d_{ij}/\partial X$ is the gradient of the distance (Appendix~\ref{app:tech}). Replacing the variance of each pair distance in Eqs.~\eqref{eq:rij} and~\eqref{eq:I} by this estimate defines the local quadratic residual
\begin{equation}
B=\frac1Q\sum_{i<j}\frac{\bigl\langle2\Delta F_a\,\kappa^{(a)}_{ij}\bigr\rangle_a}{\langle d_{ij}\rangle_a^{2}} ,
\label{eq:Bagg}
\end{equation}
a pure number that can be compared directly with $\mathcal I$. It estimates the spread that incomplete convergence would produce if every terminal configuration were a displaced copy of one minimum. The estimate requires a positive-definite projected Hessian; terminal configurations that fail this curvature test are left out of the average and counted (Appendix~\ref{app:tech}).

\subsection{Module resolution: Pair partition and orientation states}
\label{sec:module}
To locate the spread within a network, we resolve it by modules. We fit the lowest-level blocks of the nested stochastic block model~\cite{Peixoto2014}, with ($B_{\rm dc}$ blocks) and without ($B$ blocks) degree correction~\cite{Karrer2011}. The real-network pair split uses the degree-corrected partition and has 58 nontrivial cases. The common module comparison uses the 57 networks with both partitions nontrivial. The empirical labels are network properties fixed before embedding. For comparison with the SBM or the ER-derived baseline, we use the plain partition; for the DC-SBM or the degree-preserving baseline, we use the degree-corrected partition. At equal $N$, we keep the label array. For an ER-derived giant component of size $N'<N$, we draw $N'$ labels without replacement from the empirical array. For $N'>N$, we draw all $N'$ with replacement. We write $\sigma_i$ for the resulting label of node $i$.
Pairs split into intra-module ($\sigma_i=\sigma_j$) and inter-module ($\sigma_i\ne\sigma_j$) pairs. With $\mathcal I_{\rm intra}$ and $\mathcal I_{\rm inter}$ the means of $r_{ij}$ over each set,
\begin{equation}
\mathcal I=f_{\rm intra}\mathcal I_{\rm intra}
 +(1-f_{\rm intra})\mathcal I_{\rm inter},
\label{eq:pairsplit}
\end{equation}
where $f_{\rm intra}$ is the fraction of the $Q$ node pairs whose two nodes carry the same module label, $\sigma_i=\sigma_j$.

Equation~\eqref{eq:decomp} partitions terminal configurations, and Eq.~\eqref{eq:pairsplit} partitions pairs. Since $\mathcal I_{\rm between}$ and $\mathcal I_{\rm within}$ are also averages over pairs, each splits into intra- and inter-parts, and the four terms $\mathcal I_{\rm between,intra}$, $\mathcal I_{\rm between,inter}$, $\mathcal I_{\rm within,intra}$, and $\mathcal I_{\rm within,inter}$, weighted by $f_{\rm intra}$ and $1-f_{\rm intra}$, sum exactly to $\mathcal I$. This $2\times2$ table tells whether the differences between classes lie in the geometry inside modules or in the arrangement of modules. Inter-module pairs have on average larger $d^{\rm G}_{ij}$, and hence possibly smaller relative fluctuations $r_{ij}$. We therefore group pairs into shells of equal shortest-path distance, indexed by $h$. In each shell containing at least five intra- and five inter-module pairs with positive group means, we take the natural logarithm of the ratio of the two means of $r_{ij}$, intra over inter. The shell log ratio is the average of these logarithms,
\begin{equation}
\ell_{\rm sh}=\frac{\sum_h w_h\ln\bigl(\bar r_{{\rm intra},h}/\bar r_{{\rm inter},h}\bigr)}{\sum_h w_h},
\label{eq:lsh}
\end{equation}
where $\bar r_{{\rm intra},h}$ and $\bar r_{{\rm inter},h}$ are the means of $r_{ij}$ over the intra- and inter-module pairs of shell $h$, and the weight $w_h$ is the number of eligible pairs in the shell. A positive $\ell_{\rm sh}$ means that intra-module pairs scatter more at equal distance; we report the measured ER-derived baseline and leave $\ell_{\rm sh}$ undefined if no shell qualifies.

\begin{table*}[!t]
\caption{The three explanations of the spread of terminal configurations (Fig.~\ref{fig:explanations}), with the observables that test each (defined in Table~\ref{tab:observables}), the signature that the explanation predicts, and the networks in which Sec.~\ref{sec:results} finds that signature. The spectral classes are obtained as in Fig.~\ref{fig:classes}, and the signatures of the second and third explanations are the left-hand and right-hand cases of Fig.~\ref{fig:measures}.}
\label{tab:tests}
\begin{ruledtabular}
\begin{tabular}{llll}
explanation & test & signature & found in \\
\hline
(a) incomplete convergence & $B/\mathcal I$ & $B$ comparable to $\mathcal I$ & no network tested; two are inconclusive \\
(b) a few distant minima & $n_{\rm eff}/M$, $A$ & $n_{\rm eff}\ll M$, $A$ near unity & road networks, at fine resolution \\
(c) many nearby minima & $n_{\rm eff}/M$, $A$ & $n_{\rm eff}/M$ near unity, small $A$ & non-road networks \\
\end{tabular}
\end{ruledtabular}
\end{table*}

\begin{figure}[!t]
\centering
\includegraphics[width=0.95\columnwidth]{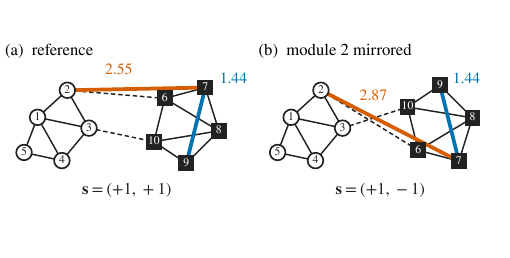}
\caption{Orientation states of a network with two modules (circles and squares; solid lines are edges within a module, and dashed lines are edges between the modules). (a) Reference configuration. (b) The same configuration with module 2 mirrored. All distances within a module remain unchanged, as for nodes 7 and 9 (blue), whereas distances between modules change, as for nodes 2 and 7 (orange). With respect to (a), the orientation state of (b) is $\mathbf s=(+1,-1)$ [Eq.~\eqref{eq:orient}].}
\label{fig:orientation}
\end{figure}

Modules can also be mirrored relative to each other, which defines discrete orientation states (Fig.~\ref{fig:orientation}). We fix a reference terminal configuration $X^{(0)}$.
For a terminal configuration $a$ and a module $\alpha$ with at least three nodes, let $O^{(a)}_\alpha$ be the orthogonal matrix, reflections included, of the orthogonal Procrustes fit of the centered module coordinates to those of the same nodes in $X^{(0)}$, and $O^{(a)}$ the same for the whole network. The orientation state of terminal configuration $a$ is
\begin{equation}
s_\alpha^{(a)}=\det O_\alpha^{(a)}\,\det O^{(a)}\in\{\pm1\},\qquad \mathbf s^{(a)}=(s_1^{(a)},\dots,s_{B'}^{(a)}),
\label{eq:orient}
\end{equation}
where $B'$ is the number of modules with at least three nodes.
The factor $\det O^{(a)}$ removes a reflection of the whole network, so a globally mirrored configuration is not a new state.
There are at most $2^{B'}$ states. In each block of 50 terminal configurations, we use its first terminal configuration as the reference, for which $\mathbf s=(+1,\dots,+1)$. For deformable modules, the partition can depend on that choice. In the first block of ca-netscience, changing the reference from configuration 0 to configuration 1 changes whether two terminal configurations share an orientation state for 466 of the $\binom{50}{2}=1225$ unordered pairs. Continuous relative rotations are outside this discrete classification.

The orientation states partition the terminal configurations of a block, just as the spectral classes do, and we describe this partition by the same two quantities, marked by the superscript $\circlearrowleft$ for orientation, the sense of circulation that a mirror image reverses. With $\hat P_{\mathbf s}$ the fraction of the 50 terminal configurations in state $\mathbf s$ and $n_{\rm st}$ the number of observed states, the effective number of orientation states is
\begin{equation}
n_{\rm eff}{}^{\!\ori}=\biggl(\sum_{\mathbf s}\hat P_{\mathbf s}^2\biggr)^{-1},
\label{eq:neffor}
\end{equation}
which lies between 1 and $n_{\rm st}$. The size-adjusted share $A^{\ori}$ is that of Eq.~\eqref{eq:adjusted} with the orientation states in place of the spectral classes and $n_{\rm st}$ in place of $n_{\rm c}$: it measures how much of the NEI lies between orientation states, beyond a random grouping of the same sizes. Both quantities, and the agreement with the spectral partition, refer to the specified reference.

A rigid reflection of module $\alpha$ leaves every distance inside the module unchanged and alters only distances between $\alpha$ and other modules. If modules were rigid, orientation states would thus contribute to $\mathcal I_{\rm between,inter}$ only, never to $\mathcal I_{\rm intra}$, and $\mathcal I_{\rm intra}$ would measure the variety of geometries inside modules. Whether modules are rigid is tested, not assumed. For a pair of terminal configurations $(a,b)$, we divide the Procrustes residual of module $\alpha$ by the root-mean-square size of the two configurations, average over pairs of terminal configurations and over modules with at least ten nodes, and compare with the same quantity for the whole network. Only if the module residual is clearly smaller than the network residual do we read orientation states as reflections of rigid modules; otherwise they are approximate labels. To test whether orientation states and spectral classes are related, we compute the adjusted mutual information (AMI)~\cite{Vinh2010} between the partitions $\{\mathbf s\}$ and $\{C_\gamma(\varepsilon=0.03)\}$ of the same terminal configurations. The AMI is zero on average for chance agreement and unity for identical partitions. It is defined only if both partitions are nontrivial, with more than one and fewer than $M$ parts, so we test this block by block and record the number of blocks in which it holds, without restricting networks by size.

\subsection{Candidate explanations and their tests}
\label{sec:readings}

We consider three explanations for the spread of the terminal configurations (Fig.~\ref{fig:explanations}); Table~\ref{tab:tests} lists the test and the signature of each. First, the observed spread could arise from incomplete convergence [Fig.~\ref{fig:explanations}(a)], in which case the local quadratic residual $B$ [Eq.~\eqref{eq:Bagg}] would be comparable to $\mathcal I$.
Second, the occupancy could concentrate in a few spectral classes that carry most of the geometric variance [Fig.~\ref{fig:explanations}(b)]. We test this at each resolution using $n_{\rm eff}(\varepsilon)/M$ and the size-adjusted between-class share $A(\varepsilon)$ [Eq.~\eqref{eq:adjusted}]. Concentration predicts $n_{\rm eff}\ll M$ together with $A$ near unity, as in the left-hand cases of Figs.~\ref{fig:measures}(a) and \ref{fig:measures}(b). The opposite pattern, that of the right-hand cases, would be $n_{\rm eff}/M$ near unity through $\varepsilon\approx0.03$ and small $A$ wherever it is defined.
Third, the spread could come from many nearby states that span many spectral classes [Fig.~\ref{fig:explanations}(c)]. At $M=50$ we count the networks in which the empirical ensemble has both larger $n_{\rm eff}$ and smaller $\hat{\mathcal I}_{50}$ than its degree-preserving null. We measure the conditional replica separations $\hat\Delta_{\rm sep}$ and $\hat\Delta_{\rm within}$ directly where defined. Equation~\eqref{eq:sepwithin} relates these terminal distances to the class occupancies. The ratio of the two distances tests whether spectral classes distinguish terminal geometries.

The Hessian measurements in Sec.~\ref{sec:hessian-results} characterize local stiffness. At the module level, we compare scatter per intra- and inter-module pair, repeat the comparison within shortest-path shells, and quantify each pair set's share of the total spread. We measure the alignment between spectral classes and module orientation states at the chosen reference. For the landscape observables of Table~\ref{tab:landnull}, the reference value for each network is the median over $R=50$ null realizations. In the $R=5$ replica-separation comparison, it is the mean over realizations with a defined statistic. We report median real-to-null ratios and two-sided sign tests over untied networks. The sign-test probabilities assume independent network-level signs and are descriptive for this collection, which includes related networks. For each of the two groups of networks in that table, we apply a Bonferroni correction across its 14 tests.

\section{Results}
\label{sec:results}

Reference~\cite{GimLee2026A} found lower NEI in most empirical non-road networks than in their degree-preserving randomizations. Using each network's null median, we find lower empirical NEI in 60 of 63 comparisons with the degree-preserving null and in 57 of 63 with the ER-derived null (Table~\ref{tab:landnull}). We ask whether incomplete convergence can explain the spread, how many spectral classes the terminal configurations occupy, and how well those classes distinguish their geometry. We then examine the contributions of intra- and inter-module pairs. We report road networks separately.

\subsection{Convergence within a basin}
\label{sec:linking}
\begin{figure}[!t]
\centering
\includegraphics[width=0.925\columnwidth]{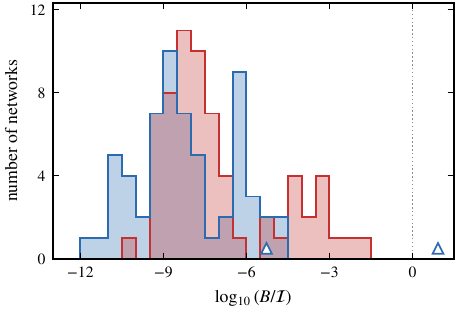}
\caption{Distribution over networks of the local quadratic residual $B$ [Eq.~\eqref{eq:Bagg}] relative to $\mathcal I$, for all 63 non-road networks (blue) and the 65 road networks with $N\le1000$ above the numerical floor (red); bins shared by both groups appear darker. Terminal configurations whose projected Hessian fails the curvature test (Appendix~\ref{app:tech}) are excluded. Open triangles mark the two non-road networks in which most of the sampled terminal configurations fail: US airports (2010), the only network to the right of the dotted line $B=\mathcal I$, and power-US-Grid, to its left.}
\label{fig:bound}
\end{figure}

If incomplete convergence accounted for the spread, its quadratic estimate $B$ [Eq.~\eqref{eq:Bagg}] would be comparable to $\mathcal I$. It is smaller by many orders of magnitude (Fig.~\ref{fig:bound}): the median $B/\mathcal I$ is $4.9\times10^{-9}$ over the 63 non-road networks and $1.0\times10^{-8}$ when the 65 road networks with $N\le1000$ above the numerical floor are included. Road and non-road networks alike lie far to the left of the line $B=\mathcal I$ in Fig.~\ref{fig:bound}, so that the verdict on incomplete convergence does not depend on the kind of network. Where a majority of the sampled terminal configurations pass the curvature test, the ratio is at most $1.6\times10^{-5}$ in the non-road networks and at most 0.019 overall, in Marseille. The test is inconclusive for two non-road networks, US airports (2010) and power-US-Grid, in which most of the sampled terminal configurations fail the curvature test. Within the quadratic approximation, incomplete convergence is thus excluded as the source of the spread in the other 61 non-road networks [Fig.~\ref{fig:explanations}(a)]. Appendix~\ref{app:tech} gives the sampling and the counts behind these numbers.

\subsection{Basin resolution: Census of 165 networks}
\label{sec:basin-results}

\begin{figure}[!t]
\centering
\includegraphics[width=0.95\columnwidth]{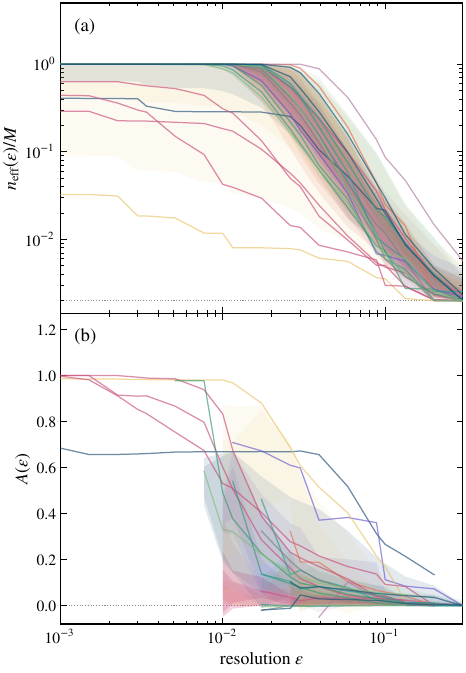}
\caption{Spectral classes of the terminal configurations of the 63 non-road networks ($M=500$ per network), cut from the complete-linkage tree of the spectral distance $D_{\rm spec}$ [Eq.~\eqref{eq:dspec}] at the resolution $\varepsilon$. Bands mark the 10--90\% and 25--75\% ranges over the networks of each category with at least four networks, colored by category (Appendix~\ref{app:networks}); each network contributes the same opacity. Lines show the networks of the six categories with two or three networks and the six networks that lie outside the Tukey fences (1.5 interquartile ranges) of their category at half or more of the resolutions in either panel. (a) Effective number of classes per terminal configuration, $n_{\rm eff}/M$, where $n_{\rm eff}$ is the Hill number of order two~\cite{Hill1973} of the class occupancies; the dotted line marks $n_{\rm eff}=1$. (b) Size-adjusted between-class share $A(\varepsilon)$ [Eq.~\eqref{eq:adjusted}]. A band is drawn where $A$ is defined for at least four networks of its category; several categories reach this threshold near $\varepsilon=0.01$, which produces the sharp left edges. The road networks are shown in Fig.~\ref{fig:basin_road}.}
\label{fig:basin}
\end{figure}
\begin{figure}[!t]
\centering
\includegraphics[width=0.95\columnwidth]{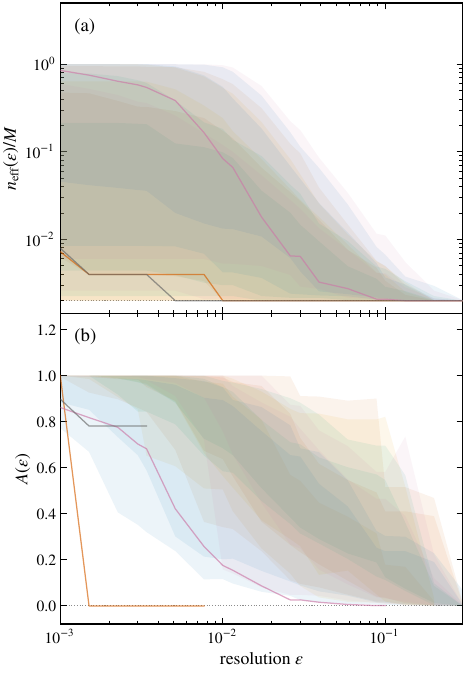}
\caption{Spectral classes of the terminal configurations of the 102 road networks, the street networks within 2~km of 101 city centers, and road-minnesota ($M=500$). Classes, measures, and shading are as in Fig.~\ref{fig:basin}, with bands colored by region (Appendix~\ref{app:networks}); lines show road-minnesota (gray), the only network in its group, and the two networks outside the Tukey fences of their region, Shanghai (orange) and Chicago (pink).}

\label{fig:basin_road}
\end{figure}

With incomplete convergence set aside, we turn to the spectral classes, which separate the two kinds of network sharply (Figs.~\ref{fig:basin} and \ref{fig:basin_road}). As in Fig.~\ref{fig:classes}, we cut the complete-linkage tree built from $D_{\rm spec}$ at 19 resolutions between $10^{-3}$ and $0.3$. At $\varepsilon=0.01$, all 500 terminal configurations occupy distinct classes in 37 of the 63 non-road networks [Fig.~\ref{fig:basin}(a)], the all-distinct case of Fig.~\ref{fig:measures}(a). The resolution at which $n_{\rm eff}/M$ reaches one half has a median of $0.022$ (interquartile range $0.019$--$0.030$). Five networks already have $n_{\rm eff}/M<0.9$ at $\varepsilon=10^{-3}$, namely ENZYMES-g295, g296, and g297, bn-mouse-vis-cortex-2, and ca-sandi auths (Fig.~\ref{fig:basin}). At $\varepsilon=0.03$, the median $n_{\rm eff}/M$ is 0.24 and it falls below one half in 47 of 63 networks. Occupancy near unity, the strict form of the signature in Table~\ref{tab:tests}, therefore holds only at finer resolution and for a subset of networks.

At $\varepsilon=0.03$, the effective number of classes is about 121 at the non-road median. The median $A$ is 0.038, indicating little geometric variance explained beyond random groups of the same sizes [Fig.~\ref{fig:basin}(b); compare the right-hand case of Fig.~\ref{fig:measures}(b)]. Four networks have $A>0.3$ at this resolution, namely bn-mouse-vis-cortex-2, ca-sandi auths, power-bcspwr10, and ca-netscience. The terminal configurations of the non-road networks thus spread over many spectral classes that carry little of the geometric spread, the signature of many nearby minima [Fig.~\ref{fig:explanations}(c)]; the few networks named above lean toward a few distant minima, so that the verdict holds for the group rather than for every member.

Road networks show the opposite pattern. In road networks the median $n_{\rm eff}/M$ is already 0.039 at $\varepsilon=10^{-3}$, and 70 of 102 networks fall below one half. The median $A$ is 1.00 at $10^{-3}$, 0.83 at 0.01, and 0.43 at 0.03 (Fig.~\ref{fig:basin_road}). Concentration in a few geometrically informative spectral classes, the case of Fig.~\ref{fig:explanations}(b), thus describes road networks particularly well at fine resolution. The same procedure therefore yields, for road networks, a few classes that organize the geometry and, for the other networks, many classes that do not; this contrast is the central result of the census. The matched-null comparison in Sec.~\ref{sec:nullcomp} tests the class counts at a common resolution.

\subsection{Hessian resolution}
\label{sec:hessian-results}

\begin{figure}[!t]
\centering
\includegraphics[width=0.95\columnwidth]{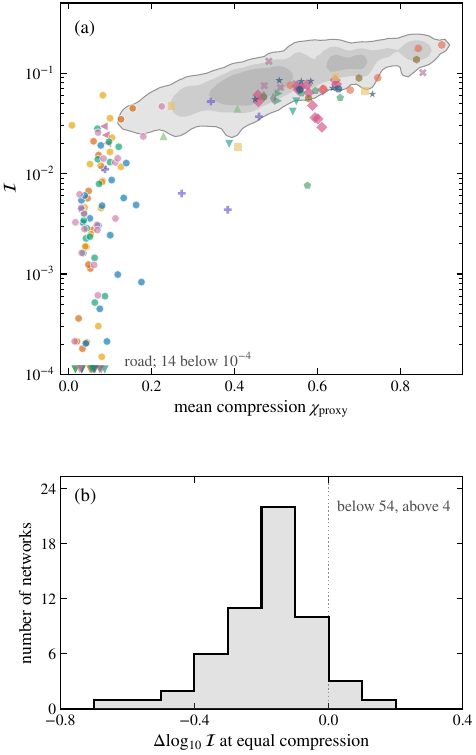}
\caption{NEI against mean compression, above the numerical floor. (a) Gray: the highest-density regions holding 50, 80, and 95\% of the 16\,499 degree-preserving and ER-derived realizations of the 165 networks ($M=50$ each), shaded with the same low opacity. Symbols, with the shapes and colors listed in Appendix~\ref{app:networks}: 158 real networks, road networks white-rimmed; the 14 road networks with $\mathcal I<10^{-4}$ are drawn as triangles at the lower edge. The NEI $\mathcal I$ is the mean over ten blocks of 50 terminal configurations, and $\chi_{\rm proxy}$ (Sec.~\ref{sec:hessian}) is that of the first block. (b) Difference $\Delta\log_{10}\mathcal I$ of 58 non-road networks from the median of the 100 realizations of other networks closest in $\chi_{\rm proxy}$, with $N$ within a factor of two; five networks without a match within 0.05 are omitted.}
\label{fig:compression_null}
\end{figure}

The Hessian shows how the two kinds of network differ mechanically. We measure the compression by the proxy $\chi_{\rm proxy}$ of Eq.~\eqref{eq:chiproxy}, which equals the signed mean compression $\chi$ at a stationary configuration with a strictly positive projected Hessian. Direct coordinate checks on the first 50 terminal configurations of 60 real networks give differences between the two of at most $2\times10^{-11}$ for the 2815 terminal configurations without a detected negative mode and at most $1.7\times10^{-3}$ for the remaining 185. The median of the per-network median $\chi_{\rm proxy}$ is 0.55 (interquartile range 0.46--0.61) for non-road networks and 0.062 (0.038--0.084) for road networks [Fig.~\ref{fig:compression_null}(a)]. Road networks, whose shortest-path distances nearly fit in the plane, are thus almost free of compression, whereas the other networks are strongly compressed, with many pairs in the state of Fig.~\ref{fig:pairblock}(c). Across the 165 networks, the fraction of soft modes ($\lambda<0.1\bar\lambda_+$) increases with $\chi_{\rm proxy}$ (Spearman $\rho=0.78$), as expected if compressed pairs are what make modes soft [Eq.~\eqref{eq:Kij}]. Of the 49 road networks with $\chi_{\rm proxy}<0.06$, 28 have zero median soft-mode fraction. The seven non-road networks with $\chi_{\rm proxy}>0.7$ have a median soft-mode fraction of 0.18. Section~\ref{sec:nullcomp} compares each network with its own randomizations.

\begin{figure*}[!t]
\begin{minipage}[t]{0.48\textwidth}
\centering
\includegraphics[width=0.86\columnwidth]{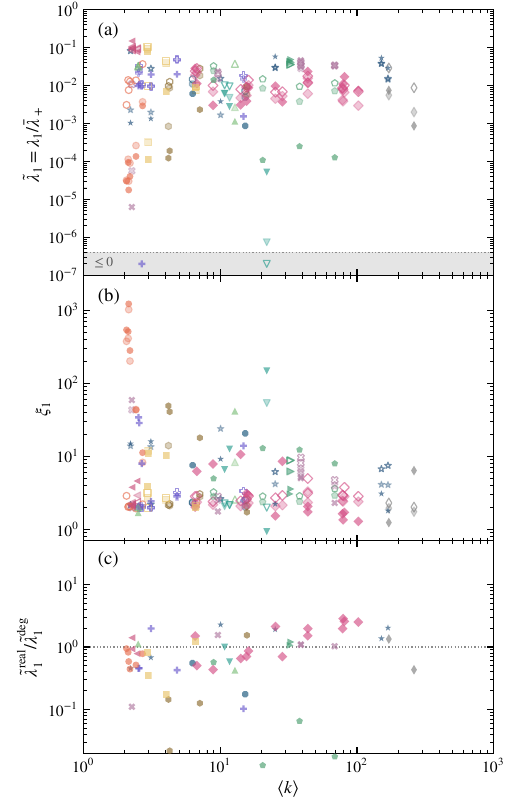}
\caption{Softest mode of the terminal Hessian against mean degree for 63 non-road networks ($2.06\le\langle k\rangle\le261.64$). Each point in (a) and (b) is a network median across 500 terminal configurations. Color and marker shape indicate the network category (Appendix~\ref{app:networks}). The real networks use solid markers, the degree-preserving nulls use translucent filled markers with an outline, and the ER-derived nulls use open markers. (a) Softest projected eigenvalue normalized by the mean positive eigenvalue, $\tilde\lambda_1=\lambda_1/\bar\lambda_+$. Medians at or below zero are plotted below the dotted line (power-US-Grid and one ER-derived null). (b) Participation number $\xi_1$ of the softest mode. (c) Ratio of the real to degree-preserving median $\tilde\lambda_1$ for the 62 networks where both are positive.}
\label{fig:hessian_sm}
\end{minipage}\hfill
\begin{minipage}[t]{0.48\textwidth}
\centering
\includegraphics[width=0.86\columnwidth]{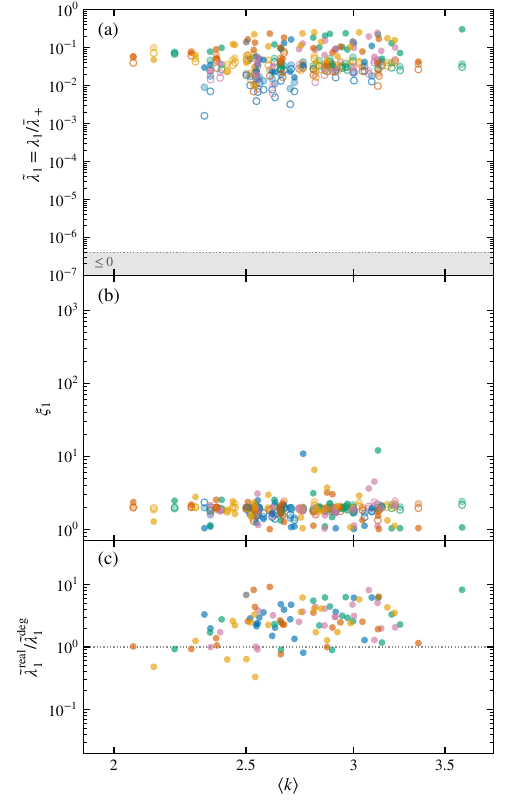}
\caption{Softest mode against mean degree in 102 road networks ($2.07\le\langle k\rangle\le3.60$). Road networks are circles colored by region (Appendix~\ref{app:networks}). Marker fills distinguish real networks and the two randomizations as in Fig.~\ref{fig:hessian_sm}. Each point in (a) and (b) is a median across 500 terminal configurations. (a) Normalized softest eigenvalue $\tilde\lambda_1$, positive for every network median. (b) Participation number $\xi_1$. (c) Ratio of the real to degree-preserving median $\tilde\lambda_1$.}
\label{fig:hessian_sm_road}
\end{minipage}
\end{figure*}

The median participation number $\xi_1$ of the softest mode is 6.4 for non-road networks and 2.0 for road networks [Figs.~\ref{fig:hessian_sm}(b) and~\ref{fig:hessian_sm_road}(b)]. In all 63 non-road networks, the per-network median $\xi_1/N$ is at most 0.15. Two retweet networks illustrate the range in absolute terms. The participation number $\xi_1$ is about 1200 of 7974 nodes in rt-mittromney and about 500 of 3609 in rt-occupywallst. The softest modes of the randomized networks are more localized at the median, with $\xi_1=2.5$ for the degree-preserving and 2.6 for the ER-derived nulls [Fig.~\ref{fig:hessian_sm}(b)]. However, the network-level sign test detects no consistent direction (Table~\ref{tab:landnull}). The participation number thus separates road from non-road networks but not real networks from their randomizations.

The normalized softest eigenvalue $\tilde\lambda_1=\lambda_1/\bar\lambda_+$ compares differently with the nulls in the two groups. In the 62 non-road networks where the real and the degree-preserving medians are both positive, their ratio exceeds unity in 25, with a median of 0.81 [Fig.~\ref{fig:hessian_sm}(c)]. The ratio grows with the mean degree $\langle k\rangle$ (Spearman $\rho=0.36$, $p=0.004$), and its median is 0.55 for $\langle k\rangle<5$ and 1.36 for $\langle k\rangle\ge20$ (22 networks each). In road networks, the real median exceeds the degree-preserving median in 90 of 102 networks and the ER-derived median in 97 [Fig.~\ref{fig:hessian_sm_road}(a)]. The median of the paired ratios is 2.54 against the degree-preserving null and 3.64 against the ER-derived null; among the 16 road networks with $\langle k\rangle<2.5$, the former is 1.32, and it also grows with mean degree [$\rho=0.33$; Fig.~\ref{fig:hessian_sm_road}(c)]. The road nulls have a median $\xi_1$ of 1.9 [Fig.~\ref{fig:hessian_sm_road}(b)]. Real road networks are thus much stiffer than their randomizations, consistent with a few well-separated minima, whereas for the other networks the comparison depends on the mean degree and has no uniform direction.

The median over networks of the per-network median softest curvature $\lambda_1$ over 500 terminal configurations is 2.9 in non-road networks and 54 in road networks; Table~\ref{tab:landnull} uses the first 50 terminal configurations (2.83 for the 63 non-road and 50.5 for the 95 road networks above the floor). Equation~\eqref{eq:Kij} shows how a compressed pair reduces the transverse curvature at fixed geometry, an effect also studied in jammed packings~\cite{Wyart2005}. Relating an observed displacement between terminal configurations to these local soft modes would require measuring its projections onto the modes.

Taken together, road networks have stiff landscapes with few soft directions, consistent with a few well-separated minima, whereas the compressed non-road networks have soft landscapes whose softest modes involve more nodes, as expected for many nearby minima. These local measurements agree with the census of Sec.~\ref{sec:basin-results}, although they do not establish the verdict by themselves.

% Figs. 10 and 11 share one two-column float (two minipages), so that the text below them
% runs evenly in both columns whatever the caption lengths.

\subsection{Comparison with matched null models}
\label{sec:nullcomp}

\begin{table*}[!t]
\caption{Landscape observables of the 63 non-road networks (upper part) and of the 95 road networks above the numerical floor (lower part; 94 city networks and road-minnesota). The real and null columns give medians across networks; the null value of each network is the median over $R=50$ realizations (Sec.~\ref{sec:data}). The count columns report how often the real value falls below or above its own null median, and $p$ is the two-sided sign test with ties omitted (Bonferroni threshold $0.0036$ for the 14 tests of each part). The outside columns count real values beyond all 50 null realizations and are descriptive. The soft-mode fraction $f_{\rm soft}$ counts all projected eigenvalues below $0.1\bar\lambda_+$, including negative values, and the effective class count is evaluated at $\varepsilon=0.03$.}
\label{tab:landnull}\label{tab:landnull_road}
\begin{ruledtabular}
\begin{tabular}{l r r c r c r c r c}
 & & \multicolumn{4}{c}{degree-preserving} & \multicolumn{4}{c}{ER-derived} \\
\cline{3-6}\cline{7-10}
observable & real & null & lower\,:\,higher & $p$ & outside & null & lower\,:\,higher & $p$ & outside \\
\hline
\multicolumn{10}{@{}l}{\textit{Non-road networks}} \\
\quad residual stress $F_\star/S_\Delta$ & 0.102 & 0.134 & \cnt{61}{2} & $4\times10^{-16}$ & \cnt{57}{1} & 0.159 & \cnt{60}{3} & $9\times10^{-15}$ & \cnt{56}{2} \\
\quad NEI $\mathcal I$ & 0.063 & 0.113 & \cnt{60}{3} & $9\times10^{-15}$ & \cnt{52}{1} & 0.137 & \cnt{57}{6} & $2\times10^{-11}$ & \cnt{50}{3} \\
\quad compression proxy $\chi_{\rm proxy}$ & 0.554 & 0.629 & \cnt{58}{5} & $2\times10^{-12}$ & \cnt{56}{4} & 0.647 & \cnt{54}{9} & $6\times10^{-9}$ & \cnt{51}{9} \\
\quad soft-mode fraction $f_{\rm soft}$ & 0.029 & 0.048 & \cnt{45}{15} & $1\times10^{-4}$ & \cnt{35}{13} & 0.021 & \cnt{24}{38} & 0.10 & \cnt{21}{35} \\
\quad softest curvature $\lambda_1$ & 2.83 & 5.31 & \cnt{34}{29} & 0.61 & \cnt{24}{20} & 7.61 & \cnt{37}{26} & 0.21 & \cnt{33}{24} \\
\quad participation $\xi_1$ & 6.50 & 2.50 & \cnt{26}{37} & 0.21 & \cnt{16}{28} & 2.59 & \cnt{23}{40} & 0.04 & \cnt{20}{37} \\
\quad classes $n_{\rm eff}(\varepsilon=0.03)/M$ & 0.521 & 0.400 & \cnt{12}{49} & $2\times10^{-6}$ & \cnt{2}{23} & 0.362 & \cnt{13}{50} & $3\times10^{-6}$ & \cnt{2}{36} \\
\hline
\multicolumn{10}{@{}l}{\textit{Road networks}} \\
\quad residual stress $F_\star/S_\Delta$ & $8.8\times10^{-3}$ & 0.102 & \cnt{95}{0} & $5\times10^{-29}$ & \cnt{92}{0} & 0.086 & \cnt{95}{0} & $5\times10^{-29}$ & \cnt{91}{0} \\
\quad NEI $\mathcal I$ & $3.2\times10^{-3}$ & 0.077 & \cnt{92}{3} & $7\times10^{-24}$ & \cnt{84}{0} & 0.065 & \cnt{92}{3} & $7\times10^{-24}$ & \cnt{81}{0} \\
\quad compression proxy $\chi_{\rm proxy}$ & 0.063 & 0.430 & \cnt{95}{0} & $5\times10^{-29}$ & \cnt{91}{0} & 0.411 & \cnt{95}{0} & $5\times10^{-29}$ & \cnt{91}{0} \\
\quad soft-mode fraction $f_{\rm soft}$ & $8.5\times10^{-4}$ & $8.4\times10^{-3}$ & \cnt{84}{8} & $4\times10^{-17}$ & \cnt{75}{2} & 0.014 & \cnt{92}{2} & $5\times10^{-25}$ & \cnt{81}{1} \\
\quad softest curvature $\lambda_1$ & 50.5 & 13.1 & \cnt{6}{89} & $5\times10^{-20}$ & \cnt{0}{81} & 9.44 & \cnt{3}{92} & $7\times10^{-24}$ & \cnt{0}{86} \\
\quad participation $\xi_1$ & 1.95 & 1.95 & \cnt{52}{43} & 0.41 & \cnt{13}{5} & 1.92 & \cnt{43}{52} & 0.41 & \cnt{15}{4} \\
\quad classes $n_{\rm eff}(\varepsilon=0.03)/M$ & 0.058 & 0.331 & \cnt{84}{11} & $5\times10^{-15}$ & \cnt{74}{2} & 0.347 & \cnt{87}{7} & $1\times10^{-18}$ & \cnt{75}{1} \\
\end{tabular}
\end{ruledtabular}
\end{table*}

We now compare the real networks with their randomizations, first observable by observable against each network's own null ensemble (Table~\ref{tab:landnull}). The null reference is the median over $R=50$ realizations. The real estimates use the first block of 50 terminal configurations, except for $\mathcal I$, which uses the ten-block mean. We then evaluate joint changes in class occupancy and spread in a separate comparison that uses the first block of $M=50$ terminal configurations of the real network and $R=5$ degree-preserving realizations of $M=50$ each.
We give each comparison as the medians of the real and null values over networks, followed by a count written as lower\,:\,higher, the number of networks whose real value lies below and above the median of its own null ensemble, as in Table~\ref{tab:landnull}. Against the degree-preserving null, the real non-road networks have less residual stress (0.102 against 0.134; 61\,:\,2, $p=4\times10^{-16}$), a smaller spread (0.063 against 0.113; 60\,:\,3), less compression (0.554 against 0.629; 58\,:\,5), and a smaller soft-mode fraction $f_{\rm soft}$ (0.029 against 0.048; 45\,:\,15 with three ties, $p=1\times10^{-4}$), all below the Bonferroni threshold of $0.0036$ for the 14 comparisons of the non-road part of the table. The softest mode alone does not separate them: $\lambda_1$ (2.83 against 5.31; 34\,:\,29, $p=0.61$) and $\xi_1$ (6.50 against 2.50; 26\,:\,37, $p=0.21$) show no detectable direction, which is not the same as showing that they are equal. The real networks are thus less frustrated than their randomizations, in that their shortest-path distances fit the plane better.

In the opposite direction, the real networks occupy more spectral classes: $\hat n_{\rm eff}(\varepsilon=0.03)/M$ is 0.521 against 0.400, larger in 49 and smaller in 12 networks, with two ties ($p=2\times10^{-6}$). The real network has more spectral classes in 45 of 63 comparisons at $\varepsilon=0.1$ ($p=9\times10^{-4}$). Among the 31 networks with no detected negative mode in the real terminal configurations, the same direction holds in 23 ($p=0.011$, nominal). Against the ER-derived null, the spread, the stress, and the compression fall in the same direction, but $f_{\rm soft}$ does not (0.029 against 0.021; 24\,:\,38, one tie, $p=0.10$), and we report the direction null by null rather than assign it to degree heterogeneity alone. Less frustration and a smaller spread therefore come together with more spectral classes, not fewer. This joint pattern is the signature of many nearby minima (Table~\ref{tab:tests}): a smaller spread among terminal configurations that nonetheless differ in curvature.

For the replica-separation comparison, we use the first $M=50$ real terminal configurations from 28 networks with $N\le2000$, and compute the mean over five degree-preserving realizations with $M=50$ terminal configurations each. We use the finite-sample decomposition of Appendix~\ref{app:ensemble} and the same input edge lengths as Ref.~\cite{GimLee2026A}, including the recorded edge weight for inf-USAir97 and unit lengths for ia-primary-school. Relative to its null mean, $\hat n_{\rm eff}(\varepsilon=0.03)$ is larger in 23 of 28 networks (median real-to-null ratio 1.208), and $\hat{\mathcal I}_{50}$ is smaller in 27 of 28 (median ratio 0.530). Both changes occur in the same 22 networks. More classes and a smaller spread thus go together network by network, not in different subsets of networks.

The mean squared replica distance conditional on different spectral classes, $\hat\Delta_{\rm sep}$, is smaller in 27 of 28 networks (median ratio 0.533). The corresponding same-class distance $\hat\Delta_{\rm within}$ is smaller in all 25 networks where it is defined (median ratio 0.462). In the other three real ensembles, every terminal configuration is in a separate class. Across the 28 real networks, the median $\hat\Delta_{\rm sep}/\hat{\mathcal I}_{50}$ is 1.021. When almost no two sampled terminal configurations share a class, Eq.~\eqref{eq:sepwithin-hat} reduces to $\hat{\mathcal I}_{50}=(49/50)\,\hat\Delta_{\rm sep}$, so that the ratio is close to $50/49\approx1.020$ from the finite-sample factor alone. Its proximity to unity therefore adds little independent information about geometric clustering.
The separation contrast $\hat\Delta_{\rm sep}/\hat\Delta_{\rm within}$ is larger in 17 and smaller in 8 networks relative to the null contrast ($p=0.11$). Across the 28 networks, the real-to-null ratios of $\hat n_{\rm eff}$ and $\hat\Delta_{\rm sep}$ have Spearman $\rho=-0.166$ ($p=0.397$). These observations support a smaller spread of terminal distances that extends across many spectral classes, which places the non-road networks closer to Fig.~\ref{fig:explanations}(c) than to Fig.~\ref{fig:explanations}(b). They constrain an occupancy-weighted mean distance and leave the spacing of individual minima unresolved.

Comparing a real network with the randomizations of other networks at matched compression gives a complementary, exploratory view [Fig.~\ref{fig:compression_null}(b)]. Among the 58 non-road networks with a match within 0.05 in $\chi_{\rm proxy}$ and $N$ within a factor of two, the real NEI is smaller in 54 (median $\Delta\log_{10}\mathcal I=-0.15$). Because matched realizations are shared between networks, the sign-test value $p=3\times10^{-12}$ is nominal, and we do not read this comparison as a test of an effect independent of compression. It suggests, without establishing, that the smaller spread of the real networks is not merely a by-product of their lower compression.

Road networks depart from their randomizations in the opposite direction. Whereas the real non-road networks occupy more spectral classes than their degree-preserving nulls, the real road networks occupy fewer. Among the 95 road networks above the numerical floor, the real network has fewer classes in 84 cases and more in 11 (Table~\ref{tab:landnull}, lower part). It also has a lower mean compression proxy in all 95 cases, a smaller $f_{\rm soft}$ in 84 of 92 untied cases, and a larger $\lambda_1$ in 89 of 95 cases. The ER-derived null gives the same directions for these observables. Randomization thus moves the two kinds of network toward each other: the real non-road networks lie further toward many nearby minima [Fig.~\ref{fig:explanations}(c)] than their nulls do, and the real road networks further toward a few distant minima [Fig.~\ref{fig:explanations}(b)]. The comparisons on the city networks reassign geographic edge lengths after rewiring, thereby changing the relationship between length and location. We did not perform compression matching for the road networks. The two nulls also appear in reverse order: in 90 of the 95 road networks above the numerical floor, the mean NEI is higher under the degree-preserving null than under the ER-derived null, an ordering that among the weighted non-road networks only the two Chilean grids, weighted by line length, share~\cite{GimLee2026A}. This is consistent with the long edges that the reassignment of physical lengths can create.

Because the categories are of unequal size, we repeated the degree-preserving sign tests with each of the 14 categories removed. The directions of the spread, the compression, and the number of classes remain below the Bonferroni threshold in every case (largest $p$: $7\times10^{-11}$, $8\times10^{-9}$, and $3\times10^{-5}$). The soft-mode fraction does not: all 14 social networks lie below their null, and without them the count is 31\,:\,15 ($p=0.026$). The smaller soft-mode fraction of the real networks is thus carried mainly by the social networks. The directions on which the verdict rests, the smaller spread and the larger number of classes, are therefore not the product of any single category.

\subsection{Module resolution: Where the terminal configurations differ}
\label{sec:module-results}

The last resolution asks where in a network the terminal configurations differ. The degree-corrected partition gives more than one block in 58 non-road networks. Of these, 57 also have more than one block in the plain partition and are included in the null comparisons in Table~\ref{tab:module-ladder}. The spectral row reports 27 of these networks with $N\le2000$. ENZYMES-g297, included in the degree-null comparison of Sec.~\ref{sec:nullcomp}, has a single plain block. For the module comparisons, we average five disjoint blocks of 50 real terminal configurations and five null realizations of 50 terminal configurations each. With five real blocks, $\mathcal I_{\rm intra}>\mathcal I_{\rm inter}$ in all 58 empirical networks (median ratio 2.75, range 1.10--24.5), and among the 54 networks with comparable shortest-path shells, $\ell_{\rm sh}$ is positive in 50 (median 0.89). Per pair, the terminal configurations thus differ most inside modules, even at equal shortest-path distance.
% CHECK (shell log ratio): Table~\ref{tab:module} lists 53 networks with a defined value (its caption says five have no eligible shell), 49 of them positive, median 0.90.
 We now place this per-pair excess on a common ladder of four nulls and resolve it by spectral class.

The median shell log ratio is 0.00 for the ER-derived null, 0.22 for the degree-preserving null, 1.21 for the SBM, 0.99 for the DC-SBM, and 0.89 for the real networks (Table~\ref{tab:module-ladder}). Relative to the ER-derived baseline, the median inter-module ratios are 0.78, 0.40, and 0.41 for the degree-preserving, SBM, and DC-SBM nulls, respectively, and 0.36 for the real networks. The corresponding intra-module ratios are 0.98, 1.39, 1.26, and 0.98. Thus, the block-model nulls reproduce lower inter-module scatter while raising intra-module scatter above the ER-derived baseline. In the paired comparisons, real intra-module scatter falls below the SBM mean in 41 of 57 networks, below the DC-SBM mean in 43, and below the ER-derived mean in 23. These counts differ from those in Ref.~\cite{GimLee2026A} (45 of 59 and 47 of 58), which uses the first block of 50 real terminal configurations and every network eligible for each null; here, the real estimate averages over five blocks across the 57 networks common to both partitions. Module structure alone therefore accounts for the smaller scatter between modules but not for the smaller scatter inside them: the real networks constrain their intra-module geometry more than block-model randomizations do.

Inter-module scatter of the empirical network is lower than the block-model mean in 44 of the 57 SBM comparisons and in 46 of the 57 DC-SBM comparisons. To measure how much each pair set contributes to the remaining gap, let $g_x=\mathcal I_x^{\rm null}-\mathcal I_x^{\rm real}$ for $x\in\{\mathrm{intra},\mathrm{inter}\}$, with both means evaluated on the partition used for that control. For networks with a positive total gap $g=f_{\rm intra}g_{\rm intra}+(1-f_{\rm intra})g_{\rm inter}$, the median signed fraction $f_{\rm intra}g_{\rm intra}/g$ is 0.41 for the SBM (45 networks) and 0.25 for the DC-SBM (46 networks). Because inter-module pairs are far more numerous, they carry the larger share at the median in both comparisons, so that most of the remaining gap lies in how the modules sit relative to one another.

\begin{table*}[!t]
\caption{Module observables for the 57 non-road networks with multiple blocks under both partitions. ER-derived and SBM realizations use the plain partition, and degree-preserving and DC-SBM realizations use the degree-corrected partition. The real column uses the degree-corrected partition; for the paired counts in the real-below row, the real network uses the null-partitioned counts. Entries for $\mathcal I_{\rm intra}$ and $\mathcal I_{\rm inter}$ are medians of network-level ratios to the ER-derived reference. The observables $\ell_{\rm sh}$, $n_{\rm eff}{}^{\!\ori}$, and $A^{\ori}$ are defined in Sec.~\ref{sec:module}. The bottom row uses the 27 of these networks with $N\le2000$.}
\label{tab:module-ladder}
\begin{ruledtabular}
\begin{tabular}{lccccc}
 & ER-derived & degree-preserving & SBM & DC-SBM & real \\
\hline
networks & 57 & 57 & 57 & 57 & 57 \\
$\ell_{\rm sh}$ & 0.00 & 0.22 & 1.21 & 0.99 & 0.89 \\
$\mathcal I_{\rm inter}/\mathcal I^{\rm gnm}_{\rm inter}$ & 1 & 0.78 & 0.40 & 0.41 & 0.36 \\
$\mathcal I_{\rm intra}/\mathcal I^{\rm gnm}_{\rm intra}$ & 1 & 0.98 & 1.39 & 1.26 & 0.98 \\
real below (intra, inter) & 23, 53 & 30, 51 & 41, 44 & 43, 46 & --- \\
\hline
$n_{\rm eff}{}^{\!\ori}$ & 49.6 & 43.9 & 35.1 & 32.0 & 30.8 \\
$A^{\ori}$ & 0.225 & 0.129 & 0.268 & 0.301 & 0.207 \\
\hline
\multicolumn{6}{l}{$N\le2000$ (27 networks)} \\
$\hat n_{\rm eff}(\varepsilon=0.03)$ & 15.7 & 18.9 & 21.5 & 24.1 & 29.1 \\
\end{tabular}
\end{ruledtabular}
\end{table*}

We next ask whether the modules themselves are reproduced and how they are oriented relative to one another. The median module-to-network Procrustes residual ratio is 0.99, and it is below unity in 34 of the 58 networks. The modules are thus reproduced barely better than the network as a whole and do not behave as rigid units. Using the first terminal configuration of each block as reference (Fig.~\ref{fig:orientation}), the median effective number of orientation states $n_{\rm eff}{}^{\!\ori}$ is 30.8 in real networks, 43.9 in the degree-preserving null, and 32.0 in the DC-SBM (Table~\ref{tab:module-ladder}). Under this reference convention, all 50 configurations have distinct orientation states in every block of 18 networks. The size-adjusted share $A^{\ori}$ of the NEI that lies between orientation states has a median of 0.207 in real networks, against 0.225, 0.129, 0.268, and 0.301 for the ER-derived, degree-preserving, SBM, and DC-SBM nulls, respectively. The orientation states of the real networks therefore explain about a fifth of the spread beyond a random grouping of the same sizes, a share within the range of the nulls. The 27-network spectral comparison at the same $M$ gives median effective class counts of 15.7 for the ER-derived null, 18.9 for the degree-preserving null, 21.5 for the SBM, 24.1 for the DC-SBM, and 29.1 for the real networks. The real networks occupy more spectral classes than all four nulls, including the block models, so that their many classes are not a consequence of their module structure. Both partitions were nontrivial in at least one block of 36 real networks. For these networks, the median adjusted mutual information~\cite{Vinh2010} is 0.002, and the maximum is 0.065.
% CHECK (AMI): the 36 values printed in Table~\ref{tab:module} have median 0.0005 and maximum 0.042 (power-bcspwr10).
 These values describe the observed agreement for this reference and eligibility rule. Orientation states and spectral classes are therefore nearly independent: the many nearby minima are not distinguished by discrete reflections of modules.

Splitting the NEI by both spectral class and module membership reveals an excess on intra-module pairs (Table~\ref{tab:module-2x2}). For each of the 58 networks, the fraction of the between-class component carried by intra-module pairs exceeds the fraction of all pairs that are intra-module. As shares of the total NEI, the median between- and within-class contributions from intra-module pairs are 0.114 and 0.074. The corresponding inter-module medians are 0.305 and 0.309. The differences between spectral classes thus fall disproportionately on pairs inside modules, in line with their larger per-pair scatter. These are medians of separate network-level fractions. Table~\ref{tab:module} in Appendix~\ref{app:networks} lists the module-resolved observables of each network.

\begin{table}[!t]
\caption{Joint decomposition of the NEI of the real networks by spectral class at $\varepsilon=0.03$ [Eq.~\eqref{eq:decomp}] and by module pair [Eq.~\eqref{eq:pairsplit}]. Entries are medians, over the 58 non-road networks with more than one block, of the share of $\mathcal I$ in each cell; the four shares of a network sum to unity, but their medians need not. The last column gives the pair fractions $f_{\rm intra}$ and $f_{\rm inter}=1-f_{\rm intra}$, the expected shares if all pairs were scattered equally.}
\label{tab:module-2x2}
\centering\small
\begin{ruledtabular}
\begin{tabular}{lccc}
 & between classes & within classes & pair fraction \\
\hline
intra-module pairs & 0.114 & 0.074 & 0.068 \\
inter-module pairs & 0.305 & 0.309 & 0.932 \\
\end{tabular}
\end{ruledtabular}
\end{table}

A separate mechanical observable compares each terminal embedding with the shortest-path metric. For each pair set $x\in\{\mathrm{intra},\mathrm{inter}\}$, we define the normalized stress of its pairs,
\[
\eta_x(X)=\frac{\sum_{(i,j)\in x}[d_{ij}(X)-d^{\rm G}_{ij}]^2}
             {\sum_{(i,j)\in x}(d^{\rm G}_{ij})^2}.
\]
We average $\eta_x$ over the first 50 empirical terminal configurations and over five randomized networks, each with 50 terminal configurations. For $Q>2\times10^6$ we estimate the sums using the same $10^6$ sampled pairs across terminal configurations of a network. With the empirical partition matched to its block model, intra-module stress is lower in the empirical network in 51 of 59 comparisons with the plain SBM and 49 of 58 with the DC-SBM. Inter-module stress is also lower in 50 of 59 and 50 of 58 comparisons, respectively. Both sets of pairs therefore contribute to the lower metric mismatch in these paired comparisons. The real networks fit the shortest-path metric better than their block models both inside and between modules, in line with their lower residual stress in Sec.~\ref{sec:nullcomp}.
Within a real network, an intra-module pair typically fluctuates more than an inter-module pair, and intra-module pairs are overrepresented in the between-class variance in all 58 networks. Inter-module pairs are numerous enough to carry most of the total spread. Across null models, preserving block structure reproduces much of the reduction in inter-module scatter. At the same time, real networks also show lower intra-module scatter than the block-model nulls in most paired comparisons. The weak agreement with the chosen orientation labels leaves the underlying deformations unresolved. The module-level picture is nonetheless consistent with the verdict: the many nearby minima of the non-road networks differ, per pair, most inside modules, and by continuous deformations rather than by discrete reflections of modules.

% Table V (two parts) belongs to the Appendix but is placed here in the source, so that both
% float pages are shipped before the bibliography begins without a \clearpage. A \clearpage
% with these floats pending fails on TeX Live 2020 (REVTeX 4.2c): "Output routine didn't use all of \box255".
\begin{table*}[tbp]
\caption{Module resolution of the 63 non-road networks, grouped by category (sources cited alongside the relevant categories or networks) and ordered by $N$. Columns $B$ and $B_{\rm dc}$: numbers of blocks of the plain and degree-corrected partitions; all other columns use the latter, and a row of dashes marks a single-block partition (five networks). Pair partition: $f_{\rm inter}$, fraction of inter-module pairs; $\mathcal I_{\rm intra}/\mathcal I_{\rm inter}$, Eq.~\eqref{eq:pairsplit}; $\ell_{\rm sh}$, the shell log ratio of Eq.~\eqref{eq:lsh}, which compares the two at equal shortest-path distance (dash: no shell with five pairs of each kind, five networks). Ratio $\rho_{\rm mod}/\rho_{\rm all}$: median Procrustes residual of the modules with at least ten nodes over that of the whole network. Orientation states among the 50 configurations of a block, Eq.~\eqref{eq:orient}: $B'$, number of modules with at least three nodes; $n_{\rm st}$ and $n_{\rm eff}{}^{\!\ori}$, number and effective number of states; $A^{\ori}$, Eq.~\eqref{eq:adjusted}, defined for $1<n_{\rm st}<50$; AMI, adjusted mutual information between the orientation states and the spectral classes at $\varepsilon=0.03$ of the same 50 configurations, defined when both partitions are nontrivial. Both $A^{\ori}$ and AMI are averaged over the blocks in which they are defined, with the number of such blocks as a superscript when it is below five; a dash marks a network with no such block.}
\label{tab:module}
\centering\scriptsize\setlength{\tabcolsep}{2.5pt}\renewcommand{\arraystretch}{0.86}
\begin{ruledtabular}
\begin{tabular}{lrrrrrrrrrrrr}
 & & & & \multicolumn{3}{c}{pair partition} & & \multicolumn{5}{c}{orientation states} \\
Network & $N$ & $B$ & $B_{\rm dc}$ & $f_{\rm inter}$ & $\mathcal I_{\rm intra}/\mathcal I_{\rm inter}$ & $\ell_{\rm sh}$ & $\rho_{\rm mod}/\rho_{\rm all}$ & $B'$ & $n_{\rm st}$ & $n_{\rm eff}{}^{\!\ori}$ & $A^{\ori}$ & AMI \\
\hline
\multicolumn{13}{@{}l}{\mkdiamond{cSocial}\ \textit{Social networks~\cite{nr}}} \\
\quad fb-pages-food~\cite{rozemberczki2019gemsec} & 620 & 29 & 19 & 0.916 & 4.41 & 1.16 & 1.04 & 19 & 48.8 & 47.6 & $0.486^{(2)}$ & $-0.005^{(2)}$ \\
\quad socfb-Caltech36~\cite{traud2012social} & 762 & 54 & 43 & 0.961 & 2.02 & 0.71 & 0.887 & 41 & 39.2 & 30.8 & 0.745 & 0.023 \\
\quad soc-wiki-Vote~\cite{leskovec2010signed} & 889 & 27 & 11 & 0.839 & 3.36 & 1.31 & 0.924 & 10 & 18.0 & 8.21 & 0.151 & 0.022 \\
\quad soc-hamsterster~\cite{soc-hamsterster} & 2000 & 222 & 176 & 0.991 & 5.89 & 0.93 & 0.894 & 160 & 50.0 & 50.0 & --- & --- \\
\quad socfb-Williams40~\cite{traud2012social} & 2788 & 249 & 172 & 0.992 & 3.24 & 1.23 & 1.37 & 171 & 50.0 & 50.0 & --- & --- \\
\quad socfb-Mich67~\cite{traud2012social} & 3745 & 318 & 261 & 0.994 & 2.27 & 0.94 & 0.456 & 252 & 49.6 & 49.2 & $0.132^{(2)}$ & $-0.002^{(2)}$ \\
\quad fb-pages-tvshow~\cite{rozemberczki2019gemsec} & 3892 & 195 & 152 & 0.991 & 8.14 & 0.87 & 0.768 & 148 & 50.0 & 50.0 & --- & --- \\
\quad soc-advogato~\cite{massa2009bowling} & 5054 & 118 & 99 & 0.935 & 1.51 & 0.47 & 1.02 & 97 & 50.0 & 50.0 & --- & --- \\
\quad fb-pages-politician~\cite{rozemberczki2019gemsec} & 5908 & 302 & 204 & 0.990 & 4.52 & 1.00 & 0.988 & 195 & 50.0 & 50.0 & --- & --- \\
\quad socfb-MIT~\cite{traud2012social} & 6402 & 496 & 402 & 0.994 & 2.80 & 1.02 & 1.21 & 386 & 50.0 & 50.0 & --- & --- \\
\quad fb-pages-government~\cite{rozemberczki2019gemsec} & 7057 & 446 & 308 & 0.995 & 3.78 & 0.97 & 0.885 & 293 & 50.0 & 50.0 & --- & --- \\
\quad soc-wiki-elec~\cite{leskovec2010signed} & 7066 & 169 & 121 & 0.956 & 4.46 & 1.49 & 0.831 & 119 & 50.0 & 50.0 & --- & --- \\
\quad socfb-Dartmouth6~\cite{traud2012social} & 7677 & 526 & 361 & 0.995 & 3.32 & 1.46 & 1.18 & 359 & 50.0 & 50.0 & --- & --- \\
\quad socfb-Duke14~\cite{traud2012social} & 9885 & 788 & 660 & 0.997 & 3.19 & 1.33 & 1.02 & 638 & 50.0 & 50.0 & --- & --- \\
\hline
\multicolumn{13}{@{}l}{\mkstar{cBrain}\ \textit{Brain networks~\cite{nr}}} \\
\quad bn-mouse-vis-cortex-2~\cite{bock2011network} & 193 & 3 & 2 & 0.108 & 2.14 & 0.78 & 0.911 & 2 & 1.2 & 1.02 & $0.010^{(1)}$ & $0.014^{(1)}$ \\
\quad bn-mouse-brain-1 & 213 & 5 & 1 & --- & --- & --- & --- & --- & --- & --- & --- & --- \\
\quad bn-macaque-rhesus-1 & 242 & 22 & 18 & 0.928 & 3.01 & 1.15 & 0.997 & 17 & 28.6 & 10.4 & 0.417 & 0.007 \\
\quad bn-mouse-kasthuri-v4~\cite{kasthuri2015saturated} & 987 & 6 & 2 & 0.264 & 1.10 & --- & 1.02 & 2 & 2.0 & 1.11 & $0.003^{(4)}$ & --- \\
\quad bn-mouse-retina-1 & 1076 & 92 & 78 & 0.983 & 8.44 & 2.17 & 0.802 & 78 & 50.0 & 50.0 & --- & --- \\
\quad bn-fly-drosophila-1~\cite{takemura2013visual} & 1770 & 48 & 30 & 0.907 & 2.22 & 0.81 & 1.03 & 29 & 23.0 & 6.20 & 0.473 & 0.030 \\
\hline
\multicolumn{13}{@{}l}{\mkplus{cPower}\ \textit{Power grids}} \\
\quad Chilean grid (reduced)~\cite{kim2018chile} & 218 & 13 & 11 & 0.870 & 8.35 & 1.27 & 1.89 & 10 & 44.8 & 40.4 & 0.077 & 0.009 \\
\quad Chilean grid (no tap)~\cite{kim2018chile} & 280 & 4 & 2 & 0.450 & 24.5 & --- & 1.24 & 2 & 2.2 & 1.98 & 0.009 & $-0.002$ \\
\quad Chilean grid (with tap)~\cite{kim2018chile} & 304 & 3 & 2 & 0.418 & 13.4 & --- & 1.16 & 2 & 2.2 & 1.27 & 0.003 & 0.023 \\
\quad power-eris1176~\cite{nr,davis2011university} & 1174 & 47 & 37 & 0.935 & 9.93 & 1.48 & 1.54 & 34 & 50.0 & 50.0 & --- & --- \\
\quad power-US-Grid~\cite{nr,watts1998collective} & 4941 & 24 & 18 & 0.891 & 1.88 & $-0.04$ & 0.0636 & 18 & 1.0 & 1.00 & --- & --- \\
\quad power-bcspwr10~\cite{nr,davis2011university} & 5300 & 57 & 44 & 0.972 & 10.3 & $-1.62$ & 0.0273 & 44 & 11.8 & 6.41 & 0.169 & 0.042 \\
\hline
\multicolumn{13}{@{}l}{\mkcircle{cRetweet}\ \textit{Retweet networks~\cite{nr}}} \\
\quad rt-twitter-copen & 761 & 3 & 2 & 0.097 & 1.62 & 0.29 & 0.565 & 2 & 2.8 & 1.87 & 0.141 & $0.000^{(2)}$ \\
\quad rt-occupywallst & 3609 & 4 & 3 & 0.349 & 1.77 & 0.22 & 1.00 & 3 & 7.0 & 4.45 & 0.000 & $-0.018$ \\
\quad rt-tcot & 4546 & 7 & 2 & 0.239 & 1.15 & 0.07 & 1.00 & 2 & 1.2 & 1.01 & $0.019^{(1)}$ & $0.001^{(1)}$ \\
\quad rt-libya & 5066 & 10 & 3 & 0.160 & 1.25 & $-0.01$ & 0.991 & 3 & 3.0 & 1.17 & 0.070 & $-0.002$ \\
\quad rt-mittromney & 7974 & 6 & 3 & 0.144 & 1.27 & $-0.05$ & 0.960 & 3 & 2.6 & 1.12 & $0.022^{(4)}$ & $0.000^{(4)}$ \\
\quad rt-lolgop & 9763 & 4 & 5 & 0.188 & 1.39 & 0.05 & 0.955 & 4 & 12.6 & 7.62 & 0.000 & 0.004 \\
\hline
\multicolumn{13}{@{}l}{\mkcross{cInteraction}\ \textit{Interaction networks~\cite{nr}}} \\
\quad ia-infect-hyper~\cite{isella2011what} & 113 & 4 & 1 & --- & --- & --- & --- & --- & --- & --- & --- & --- \\
\quad ia-radoslaw-email~\cite{michalski2011matching} & 167 & 9 & 5 & 0.709 & 2.31 & 0.89 & 1.08 & 5 & 8.6 & 3.76 & 0.148 & $-0.013$ \\
\quad ia-primary-school~\cite{stehle2011high} & 242 & 22 & 19 & 0.946 & 7.92 & 1.90 & 0.991 & 19 & 42.0 & 35.0 & 0.676 & 0.008 \\
\quad ia-email-univ & 1133 & 44 & 28 & 0.948 & 2.57 & 0.90 & 1.10 & 28 & 39.6 & 26.3 & $0.412^{(4)}$ & $-0.023^{(4)}$ \\
\quad ia-reality~\cite{eagle2006reality} & 6809 & 8 & 2 & 0.024 & 2.37 & 0.85 & 1.16 & 2 & 1.8 & 1.08 & $0.067^{(4)}$ & --- \\
\end{tabular}
\end{ruledtabular}
\end{table*}

\begin{table*}[tbp]
\addtocounter{table}{-1}
\caption{Continued.}
\centering\scriptsize\setlength{\tabcolsep}{2.5pt}\renewcommand{\arraystretch}{0.86}
\begin{ruledtabular}
\begin{tabular}{lrrrrrrrrrrrr}
 & & & & \multicolumn{3}{c}{pair partition} & & \multicolumn{5}{c}{orientation states} \\
Network & $N$ & $B$ & $B_{\rm dc}$ & $f_{\rm inter}$ & $\mathcal I_{\rm intra}/\mathcal I_{\rm inter}$ & $\ell_{\rm sh}$ & $\rho_{\rm mod}/\rho_{\rm all}$ & $B'$ & $n_{\rm st}$ & $n_{\rm eff}{}^{\!\ori}$ & $A^{\ori}$ & AMI \\
\hline
\multicolumn{13}{@{}l}{\mkpoly{cBiological}{5}{0}\ \textit{Biological networks~\cite{nr}}} \\
\quad bio-celegans & 453 & 25 & 16 & 0.876 & 2.69 & 0.60 & 1.06 & 13 & 8.0 & 2.26 & 0.375 & 0.006 \\
\quad bio-SC-LC & 1999 & 152 & 119 & 0.969 & 3.17 & 0.29 & 0.972 & 113 & 50.0 & 50.0 & --- & --- \\
\quad bio-WormNet-v3~\cite{cho2014wormnet} & 2274 & 229 & 224 & 0.988 & 20.3 & 1.91 & 1.43 & 168 & 50.0 & 50.0 & --- & --- \\
\quad bio-DM-CX & 4032 & 245 & 203 & 0.992 & 2.07 & 0.40 & 0.0980 & 201 & 17.4 & 5.77 & 0.111 & 0.010 \\
\hline
\multicolumn{13}{@{}l}{\mksquare{cCollaboration}\ \textit{Collaboration networks~\cite{nr}}} \\
\quad ca-sandi auths & 81 & 1 & 1 & --- & --- & --- & --- & --- & --- & --- & --- & --- \\
\quad ca-netscience~\cite{newman2006finding} & 352 & 15 & 13 & 0.904 & 8.13 & 1.18 & 0.416 & 13 & 6.0 & 2.77 & 0.383 & $-0.004$ \\
\quad ca-GrQc & 4057 & 54 & 66 & 0.758 & 1.24 & 0.22 & 0.870 & 66 & 45.4 & 38.1 & 0.443 & $-0.004$ \\
\quad ca-Erdos992~\cite{batagelj2000some} & 5026 & 14 & 12 & 0.285 & 2.48 & 0.83 & 0.636 & 12 & 7.0 & 2.38 & 0.248 & --- \\
\hline
\multicolumn{13}{@{}l}{\mkpoly{cWeb}{6}{0}\ \textit{Web networks~\cite{nr}}} \\
\quad web-polblogs~\cite{adamic2005political} & 643 & 18 & 10 & 0.740 & 4.38 & 1.46 & 1.45 & 10 & 28.2 & 10.4 & 0.174 & $-0.001$ \\
\quad web-edu & 3031 & 112 & 59 & 0.975 & 1.54 & 0.46 & 0.637 & 57 & 50.0 & 50.0 & --- & --- \\
\quad web-EPA & 4253 & 75 & 46 & 0.800 & 1.79 & 0.28 & 0.970 & 45 & 50.0 & 50.0 & --- & --- \\
\quad web-spam & 4767 & 218 & 114 & 0.955 & 2.64 & 0.98 & 1.28 & 113 & 49.6 & 49.2 & $0.261^{(2)}$ & $-0.002^{(2)}$ \\
\hline
\multicolumn{13}{@{}l}{\mkpoly{cChemistry}{3}{90}\ \textit{Chemical compounds~\cite{nr,borgwardt2005protein}}} \\
\quad ENZYMES-g297 & 121 & 1 & 2 & 0.219 & 2.88 & 2.37 & 1.46 & 2 & 2.2 & 1.53 & 0.032 & 0.023 \\
\quad ENZYMES-g295 & 123 & 1 & 1 & --- & --- & --- & --- & --- & --- & --- & --- & --- \\
\quad ENZYMES-g296 & 125 & 1 & 1 & --- & --- & --- & --- & --- & --- & --- & --- & --- \\
\hline
\multicolumn{13}{@{}l}{\mkpoly{cEcology}{3}{-90}\ \textit{Ecological networks~\cite{nr}}} \\
\quad eco-foodweb-baydry & 128 & 19 & 17 & 0.941 & 2.59 & 1.01 & 1.07 & 17 & 11.0 & 2.88 & 0.404 & 0.025 \\
\quad eco-foodweb-baywet & 128 & 22 & 15 & 0.930 & 2.53 & 1.02 & 1.10 & 15 & 14.8 & 4.83 & 0.463 & $-0.021$ \\
\hline
\multicolumn{13}{@{}l}{\mkpoly{cTransportation}{3}{180}\ \textit{Transportation, airport}} \\
\quad US airports (2010)~\cite{opsahl2011anchorage} & 1572 & 57 & 39 & 0.877 & 1.48 & 0.54 & 0.515 & 35 & 50.0 & 50.0 & --- & --- \\
\quad Openflights airports (2010)~\cite{opsahl2011anchorage} & 2905 & 126 & 78 & 0.976 & 12.0 & 1.45 & 0.280 & 78 & 40.8 & 32.9 & 0.741 & 0.009 \\
\quad Global air network (2023)~\cite{openflights} & 3231 & 129 & 88 & 0.972 & 7.45 & 0.83 & 0.623 & 85 & 49.8 & 49.6 & $0.655^{(1)}$ & $-0.001^{(1)}$ \\
\hline
\multicolumn{13}{@{}l}{\mkthindiamond{cEconomic}\ \textit{Economic networks~\cite{nr,davis2011university}}} \\
\quad econ-mbeacxc & 487 & 36 & 29 & 0.958 & 1.44 & --- & 0.810 & 29 & 30.0 & 16.7 & 0.398 & 0.031 \\
\quad econ-psmigr1 & 3140 & 147 & 107 & 0.986 & 4.70 & 1.91 & 0.763 & 107 & 50.0 & 50.0 & --- & --- \\
\hline
\multicolumn{13}{@{}l}{\mkpoly{cInfrastructure}{3}{0}\ \textit{Infrastructure networks~\cite{nr}}} \\
\quad inf-USAir97 & 332 & 20 & 16 & 0.880 & 1.85 & --- & 1.01 & 16 & 48.0 & 46.1 & 0.199 & $-0.004$ \\
\quad inf-euroroad & 1039 & 4 & 2 & 0.453 & 4.66 & 1.44 & 0.591 & 2 & 2.4 & 1.96 & $0.172^{(4)}$ & $0.002^{(4)}$ \\
\hline
\multicolumn{13}{@{}l}{\mkpoly{cTechnological}{8}{0}\ \textit{Technological networks~\cite{nr}}} \\
\quad tech-routers-rf & 2113 & 64 & 40 & 0.949 & 2.71 & 0.75 & 1.15 & 37 & 49.0 & 48.2 & $0.447^{(3)}$ & $-0.002^{(3)}$ \\
\quad tech-WHOIS & 7476 & 198 & 157 & 0.966 & 2.83 & 0.64 & 0.738 & 140 & 49.2 & 48.2 & $0.445^{(3)}$ & $-0.001^{(2)}$ \\
\end{tabular}
\end{ruledtabular}
\end{table*}

\section{Summary and outlook}
\label{sec:discussion}
We have asked what lies behind the spread of stress-minimized network embeddings: incomplete convergence, a few distant minima, or many nearby minima. To separate these explanations, we have sampled 500 terminal configurations for each of 165 empirical networks under one relaxation protocol, grouped them into spectral classes by the lower end of their stress-Hessian spectra, and decomposed the NEI into the parts between and within these classes. We have also resolved the spread by network modules and compared the observables with degree-preserving, ER-derived, and block-model randomizations. Two small cases, the triangle on a line (Appendix~\ref{sec:multistab}) and the star in the plane, have shown that minima with different geometries can share a single Hessian spectrum, so that curvature and geometry must be measured separately.

We have found that a small spread of terminal pair distances can coexist with substantial variation in local curvature. Of the three explanations sketched in Fig.~\ref{fig:explanations} and listed in Table~\ref{tab:tests}, incomplete convergence [Fig.~\ref{fig:explanations}(a)] is excluded in 61 of 63 non-road networks, where it accounts for a negligible part of the spread within the quadratic approximation. Concentration in a few spectral classes that carry the spread [Fig.~\ref{fig:explanations}(b)] describes road networks at fine resolution; at $\varepsilon=0.03$, the median size-adjusted between-class share is 0.43 for road networks, compared with 0.038 for non-road networks. In non-road networks, the effective number of occupied spectral classes exceeds the degree-preserving baseline in 49 of 61 untied comparisons, and more occupied classes together with a smaller spread are consistent with many states lying close together [Fig.~\ref{fig:explanations}(c)]. In this sense, the complexity of these networks extends to their stress landscape, which is rugged in curvature, as the landscapes of disordered systems are, while the geometry it produces varies little. The bound $\Delta_{\rm sep}\le\mathcal I/(1-n_{\rm eff}^{-1})$ constrains their separation on average but does not resolve it state by state.

At the module level, we have found that the block-model controls reproduce much of the reduction in inter-module scatter relative to the ER-derived baseline, with median inter-module ratios of 0.40 for the SBM, 0.41 for the DC-SBM, and 0.36 for the empirical networks (Table~\ref{tab:module-ladder}). Intra-module scatter in the empirical network is nevertheless lower than the corresponding block-model mean in 41 of 57 SBM comparisons and 43 of 57 DC-SBM comparisons, and inter-module pairs carry the larger share of the remaining gap at the median. Within each empirical ensemble, intra-module pairs contribute disproportionately to the between-spectral-class variance (Table~\ref{tab:module-2x2}).

The mechanical reading of the stress (Appendix~\ref{app:tech}) places these findings in a definite setting. The complete spring framework of a noncollinear planar configuration with all pair distances positive is infinitesimally rigid, and at force balance its residual tensions lie in a self-stress space of dimension $(N-2)(N-3)/2$. The softest projected mode typically involves few nodes, with a median participation number of 6.4 in the non-road sample. Local curvature, however, describes the response to an infinitesimal perturbation of a single configuration. Establishing whether distinct configurations differ along those directions would require measuring the projection of their aligned displacement onto the local soft modes.

These findings come with limits of scope. They describe one sampling protocol for two-dimensional raw stress. The terminal distribution is the sampling measure of the relaxation algorithm and not a Boltzmann distribution, and a spectral class is not a basin of attraction (Appendix~\ref{app:ensemble}). Spectra can merge distinct geometries, including automorphism images, and finite stopping can separate spectra near one minimum. The spectral classes also rest on the conventions of Eq.~\eqref{eq:dspec}, the number of modes compared and the floor for nonpositive eigenvalues, and the soft-mode fraction rests on the threshold of Eq.~\eqref{eq:fsoft}; we have kept all of these fixed. The directly measured separations in Eq.~\eqref{eq:sepwithin} are conditional distances between replicas assigned to spectral classes. When same-class pairs are rare, their between-class counterpart largely reproduces the total spread. This comparison uses 28 non-road networks with degree-preserving null spectra, and the four-null spectral comparison uses 27 with both block partitions nontrivial. The local quadratic residual is available for all 63 non-road networks and 65 road networks above the numerical floor, with $N\le1000$, and is conditional on the terminal configurations passing the curvature test.

These limits point to three direct extensions. Identifying geometric rather than spectral states, and certifying each as a minimum with a positive curvature margin, would turn the explanation by nearby states into a direct measurement of their separation. Removing the prestress at fixed geometry would separate the longitudinal and transverse contributions to the curvature in each network. Finally, the same decomposition applies to other embedding objectives and to dimensions other than two, where the balance between constraints and degrees of freedom changes.

Beyond these extensions, our construction gives an abstract network a material instantiation, which connects it to the study of physical networks, whose nodes and edges are objects with positions, shapes, and volumes~\cite{Dehmamy2018,Liu2021,Posfai2024,Both2026}. There, the layout is part of the data, and the question is how physical constraints shape the structure: volume exclusion forbids edge crossings, correlates the adjacency matrix with the layout, and ends in a jammed state in which the adjacency matrix alone describes the system~\cite{Posfai2024}. The layouts themselves have been analyzed as minima of an elastic energy under a noncrossing condition~\cite{Dehmamy2018}. In the present work, the direction is reversed. Only the adjacency matrix is given, a relaxation generates the layout, and the NEI and the spectral classes measure how far the topology falls short of fixing it. The two ends meet in the road networks, whose edge lengths are distances in physical space: they concentrate in a few spectral classes, and those classes organize their geometry (median between-class share 0.43, against 0.038 for the other networks). A network that already has a layout in the plane is thus re-embedded with little ambiguity, whereas a network without one admits many nearly equivalent layouts.

The correspondence with physical networks is both mechanical and geometric. Network-based metamaterials realize networks as elastic solids whose ligament lengths, thicknesses, and connectivities span orders of magnitude, and their stored energy follows from these geometric features~\cite{Both2026}. In our auxiliary framework, every node pair is a ligament of equal stiffness whose rest length is the shortest-path distance; thus, the heterogeneity resides solely in the rest lengths, and the residual tensions, the compression proxy, and the localized soft modes constitute its mechanical response. Two differences limit the analogy. Our springs are not physical objects: they pass through one another, so nothing but the energy separates two terminal configurations, whereas edges that cannot cross confine a physical network to the layouts that can be deformed into one another without crossings, its isotopy class~\cite{Liu2021}. In addition, our framework is complete, with $N(N-1)/2$ springs, whereas a physical network has ligaments only along its edges. Imposing volume exclusion on the relaxation, or restricting the springs to the edges, would test how much of the multiplicity reported here survives in a material realization. Planar networks generated from point patterns, such as the hyperuniform and Poisson patterns compared in Ref.~\cite{Raj2025}, would be natural test cases, because their layouts are given by construction and can be compared with the re-embedded ones.

In conclusion, for the specified relaxation protocol, effective spectral-class occupancy and pair-distance spread describe distinct properties of the sampled ensemble. Their joint measurement shows that curvature can vary substantially across embeddings whose labeled pair distances differ little. In this sense, the reproducibility of an embedding and the simplicity of its stress landscape are separate questions.

\begin{acknowledgments}
We thank Mason A. Porter for his interest in our work and for drawing our attention to networks generated from point patterns as test cases. This research was supported by the National Research Foundation of Korea (NRF) under the grant RS-2026-25468383 (S.H.L.).
\end{acknowledgments}

\section*{Data availability}
The data that support the findings of this article are openly available. The empirical networks are available from the public sources cited in Sec.~\ref{sec:data}, and the per-network results that underlie the figures and tables are available in a public repository~\cite{GimLeeCode}.

\section*{AI use disclosure}
The authors used Claude (Anthropic), a large language model, in developing the analysis code, producing figures, and preparing and revising the manuscript, including explanatory passages and the interpretation of results. The authors reviewed and verified all AI-assisted output and take full responsibility for the content of this article.

\appendix

\section{Network categories and module-resolved observables}
\label{app:networks}

\newcommand{\cat}[3]{#1~\mbox{(#2, $n=#3$)}}
Marker shape and color mark the category, in $14$ categories:
\cat{social}{\mkdiamond{cSocial}}{14},
\cat{brain}{\mkstar{cBrain}}{6},
\cat{power}{\mkplus{cPower}}{6},
\cat{retweet}{\mkcircle{cRetweet}}{6},
\cat{interaction}{\mkcross{cInteraction}}{5},
\cat{biological}{\mkpoly{cBiological}{5}{0}}{4},
\cat{collaboration}{\mksquare{cCollaboration}}{4},
\cat{web}{\mkpoly{cWeb}{6}{0}}{4},
\cat{chemistry}{\mkpoly{cChemistry}{3}{90}}{3},
\cat{ecology}{\mkpoly{cEcology}{3}{-90}}{2},
\cat{transportation}{\mkpoly{cTransportation}{3}{180}}{3},
\cat{economic}{\mkthindiamond{cEconomic}}{2},
\cat{infrastructure}{\mkpoly{cInfrastructure}{3}{0}}{2},
and \cat{technological}{\mkpoly{cTechnological}{8}{0}}{2}.
Road networks (the street networks within 2~km of 101 city centers and road-minnesota) are circles colored by region:
\cat{Asia}{\mkcircle{cAsia}}{20},
\cat{Africa}{\mkcircle{cAfrica}}{21},
\cat{Europe}{\mkcircle{cEurope}}{20},
\cat{Latin America}{\mkcircle{cLatinAmerica}}{20},
\cat{United States}{\mkcircle{cUS}}{20},
and \cat{road-minnesota}{\mkcircle{cRoadOther}}{1}.
These markers identify the networks in Figs.~\ref{fig:compression_null}(a), \ref{fig:hessian_sm}, and~\ref{fig:hessian_sm_road} and in Table~\ref{tab:module}, and the bands of Figs.~\ref{fig:basin} and~\ref{fig:basin_road} use the same colors.

\section{Sampling measure, limiting cases, and estimators of the terminal ensemble}
\label{app:ensemble}

\subsection{Sampling measure and basins}
The distribution $\mu_{G,\Pi}$ is the sampling measure of an algorithm, not the Boltzmann distribution of a system in contact with a heat bath, with the stress as its energy. In the limit of zero temperature, the Boltzmann distribution concentrates on the global minimum, whereas under $\mu_{G,\Pi}$ a minimum of higher energy appears often if its basin is large. Physically, $\mu_{G,\Pi}$ describes athermal relaxation from a prescribed distribution in a finite box; we do not read that distribution as a Boltzmann distribution at infinite temperature. The connection to inherent-structure sampling~\cite{Stillinger1982} lies in the basin-based description. The algorithmic basin of $\Phi_{G,\Pi}$ differs in general from the catchment basin of steepest descent, and the visiting frequency of a terminal configuration differs from the basin volume measured by dedicated methods~\cite{Xu2011,Martiniani2016}.

Quantities built from pair distances are invariant under the Euclidean group $\mathrm{E}(p)$ of translations, rotations, and reflections of $\mathbb R^p$. Node relabeling and network automorphism are handled separately, as identity conventions (Sec.~\ref{sec:basin}). When the convergent limit $\Phi^{\infty}_{G,\Pi}$ exists, the basin $\mathcal B_\gamma$ of an attracting stationary configuration $X^\star_\gamma$ is the set of initial configurations that the map carries to $X^\star_\gamma$ or to one of its images under $\mathrm{E}(p)$; its weight is the probability $\nu(\mathcal B_\gamma)$ of starting in it.
For terminal configurations stopped after finitely many steps, what we measure is instead the occupancy of a spectral class $C_\gamma(\varepsilon)$, that is, the probability that a run ends in it (Sec.~\ref{sec:basin}).
Identifying the two requires convergence and state identification, and we do not assume either.

\subsection{Limiting cases of the decomposition}
Consider classes with zero internal spread and equal normalized separations $\lVert\langle\boldsymbol\zeta\rangle_\gamma-\langle\boldsymbol\zeta\rangle_{\gamma'}\rVert=\Lambda$ between all pairs of class means. Then
\begin{equation}
\mathcal I=D\bigl(1-n_{\rm eff}^{-1}\bigr),\qquad D=\frac{\Lambda^2}{2Q},
\label{eq:saturation}
\end{equation}
where $1-n_{\rm eff}^{-1}=1-\sum_\gamma P_\gamma^2$ is the Gini--Simpson index. For two classes with occupancies $P$ and $1-P$ and class means $d^{(1)}_{ij}$ and $d^{(2)}_{ij}$, this reduces, pair by pair, to $\operatorname{Var}d_{ij}=P(1-P)\bigl(d^{(1)}_{ij}-d^{(2)}_{ij}\bigr)^2$, so that equal occupancies with different separations give different $\mathcal I$.
In this limiting case, $1-n_{\rm eff}^{-1}$ equals $1/2$ for two equally occupied classes and tends to unity as $n_{\rm eff}$ grows. For empirical spectral classes with internal spread, Eq.~\eqref{eq:sepwithin} instead gives a bound on the mean distance between replicas in different classes. The within-class term can include distinct geometries, automorphism images, and finite stopping residuals.
With $\Delta_{\rm within}=0$ and equal separations, Eq.~\eqref{eq:sepwithin} reduces to Eq.~\eqref{eq:saturation}. In the saturated regime, $\sum_\gamma P_\gamma^2=n_{\rm eff}^{-1}\to0$ and $\mathcal I\to\Delta_{\rm sep}$, so that a decrease of $\Delta_{\rm sep}$ carries almost the same information as a decrease of $\mathcal I$.

\subsection{Finite-sample estimators}
With $\mathbf z$ the vector of the sample-normalized distances $z_{ij}=d_{ij}/\langle d_{ij}\rangle_a$ and variance divisor $M$, the empirical statistic is $\hat{\mathcal I}_M=[(M-1)/(2QM)]\langle\lVert\mathbf z^{(a)}-\mathbf z^{(b)}\rVert^2\rangle_{a\ne b}$. Its sample-mean denominator induces finite-$M$ bias. For the separations of Eq.~\eqref{eq:sepwithin}, the corresponding identity over the pairs $a\ne b$ of a sample is
\begin{equation}
\hat{\mathcal I}_M=\frac{M-1}{M}\Bigl[(1-\hat\phi_{\rm s})\hat\Delta_{\rm sep}
+\hat\phi_{\rm s}\hat\Delta_{\rm within}\Bigr],
\label{eq:sepwithin-hat}
\end{equation}
where $\hat\phi_{\rm s}=\sum_\gamma M_\gamma(M_\gamma-1)/[M(M-1)]$.
This fraction of same-class pairs of terminal configurations differs
from $\sum_\gamma\hat P_\gamma^2$ by $O(1/M)$.
Recomputing $\hat{\mathcal I}_M$ from the right-hand side reproduces it to a relative error of at most $2\times10^{-15}$.
The statistic $\hat\Delta_{\rm within}$ is defined only if some class holds at least two terminal configurations; if all terminal configurations are singletons, $\hat{\mathcal I}_M=[(M-1)/M]\hat\Delta_{\rm sep}$, and we count such networks in the tables.

\subsection{Relaxation and gradient convention}
The Hessian expressions of Sec.~\ref{sec:hessian} hold for configurations with $d_{ij}>0$ for all pairs, so we record the smallest pair distance for every terminal configuration and do not apply smooth-Hessian tests to configurations with collisions. As in Ref.~\cite{GimLee2026A}, the code supplies $\nabla F/2$ to the L-BFGS-B method as the gradient of the objective in Eq.~\eqref{eq:stress}, that is, the gradient of the unit-stiffness spring energy $F/2$; the stationary configurations are those of the exact gradient. The local quadratic estimate in Eq.~\eqref{eq:Bagg} uses the objective gradient and Hessian evaluated at the stored terminal configuration. The monotonic decrease of $F$ under SMACOF concerns the objective values; convergence of the coordinates and certification of a minimum require further conditions~\cite{deLeeuw1988}.

\section{Mechanical correspondence and numerical details of the Hessian}
\label{app:tech}\label{sec:mech}

\subsection{Springs, self-stress, and the virial identity}
The stress and its Hessian have a direct mechanical reading. With $e_{ij}=d_{ij}-d_{ij}^{\rm G}$, the energy reads $F=\sum_{i<j}e_{ij}^2$. A Hookean spring stores half its stiffness times its squared extension, so that $F$ is the energy of a network of springs of stiffness 2 with tensions $t_{ij}=2e_{ij}$.
The net force on node $i$ is $-\nabla_iF=-\sum_{j\ne i}t_{ij}\mathbf u_{ij}$, with $t_{ij}>0$ for tension and $t_{ij}<0$ for compression. Since $\nabla F=\mathsf R^{\mathsf T}\mathbf t$, a stationary point is a configuration with $\mathsf R^{\mathsf T}\mathbf t=0$, in which the residual tensions balance without external load: a self-stress. In this appendix, stress and self-stress have their mechanical meaning, a set of tensions, unlike the raw stress $F$ of Eq.~\eqref{eq:stress}, which is an energy. The energy of a stationary point is
\begin{equation}
F_\star=\frac14\sum_{i<j}t_{ij}^2,
\label{eq:selfstress}
\end{equation}
and we normalize energies by $S_\Delta$ [Eq.~\eqref{eq:resstress}]. We report $F(X_{\rm term})/S_\Delta$ for the sampled terminal configurations. This value bounds the global residual $\inf_X F(X)/S_\Delta$ from above. Interpreting the terminal tension vector as a self-stress additionally requires force balance.
Since $\sum_i\mathbf x_i\cdot\nabla_iF=\sum_{i<j}t_{ij}d_{ij}$, stationarity along the dilation alone, $\partial_cF(cX)|_{c=1}=0$, gives the virial identity
\begin{equation}
\sum_{i<j}t_{ij}d_{ij}=0\quad\Longleftrightarrow\quad\sum_{i<j}d_{ij}^2=\sum_{i<j}d_{ij}^{\rm G}d_{ij}.
\label{eq:virial}
\end{equation}
At a stationary point with $F_\star>0$ and positive pair distances, the virial identity requires both positive and negative tensions. The identity weights each tension by its realized length and therefore leaves the sign of $\overline{d^{\rm G}/d}-1$ undetermined.

\subsection{Stiffness and prestress parts}
Collecting the longitudinal terms of Eq.~\eqref{eq:Kij} into a stiffness part gives the exact split
\begin{align}
H &= H_{\rm s}+H_{\rm P},\qquad
H_{\rm s}=2\,\mathsf R^{\mathsf T}\mathsf R,\label{eq:stiffsplit}\\
\mathbf v^{\mathsf T}H_{\rm P}\mathbf v
&=\sum_{i<j}\frac{t_{ij}}{d_{ij}}
\bigl\lVert(I_p-\mathbf u_{ij}\mathbf u_{ij}^{\mathsf T})
(\mathbf v_i-\mathbf v_j)\bigr\rVert^2 ,\label{eq:prestress}
\end{align}
where $\mathsf R$ is the $Q\times Np$ rigidity matrix, with one row for each node pair and one column for each coordinate. We normalize it by the pair distances, so that the row of pair $(i,j)$ is the gradient $\partial d_{ij}/\partial X$, that is, the vector of the partial derivatives of $d_{ij}$ with respect to each coordinate of the configuration $X$: it carries $\mathbf u_{ij}^{\mathsf T}$ in the $p$ columns of node $i$, $-\mathbf u_{ij}^{\mathsf T}$ in those of node $j$, and zeros elsewhere, and is the vector $\mathbf b_{ij}^{\mathsf T}$ of Sec.~\ref{sec:hessian}. The stiffness part $H_{\rm s}$ is positive semidefinite, and every compressed pair contributes negatively to the prestress part $H_{\rm P}$. The same Hessian can be regrouped as~\cite{ConnellyWhiteley1996}
\begin{align}
H &= \mathsf R^{\mathsf T}\operatorname{diag}\left(\frac{2d_{ij}^{\rm G}}{d_{ij}}\right)\mathsf R+\Omega\otimes I_p,
\label{eq:split}\\
\Omega &= \sum_{i<j}\omega_{ij}\,(\mathbf 1_i-\mathbf 1_j)(\mathbf 1_i-\mathbf 1_j)^{\mathsf T},
\qquad \omega_{ij}=\frac{t_{ij}}{d_{ij}},
\label{eq:Omega}
\end{align}
where $\mathbf 1_i$ is the indicator vector of node $i$ and the first term is positive semidefinite because $d_{ij}^{\rm G}>0$.

Equations~\eqref{eq:stiffsplit} and \eqref{eq:split} are two rearrangements of one matrix, so the stress term $\Omega\otimes I_p$ should not be identified with the transverse prestress of Eq.~\eqref{eq:prestress}. If every pair is in tension ($\omega_{ij}\ge0$), $\Omega$ is a weighted Laplacian and $H$ is positive semidefinite. A negative mode, therefore, requires compressed pairs; this condition is necessary but not sufficient. By the virial identity of Eq.~\eqref{eq:virial}, a noncolliding stationary point with positive stress, $F>0$, always holds both tension and compression, so the presence of compressed pairs alone does not distinguish stable from unstable terminal configurations. Stability is decided mode by mode, from the geometry, the longitudinal stiffness, and the signed transverse curvature together. The parallel with jammed packings~\cite{Wyart2005} is limited to the structure of this expansion.

\subsection{Constraint counting}
Constraint counting places the frustration in a definite space. With $r=\operatorname{rank}(\mathsf RZ)$, the number of infinitesimal flexes beyond rigid motions is $n_{\rm f}=n-r$ and the dimension of the self-stress space is $n_{\rm ss}=Q-r$, so that $n_{\rm f}-n_{\rm ss}=n-Q$~\cite{Calladine1978,PellegrinoCalladine1986}.
In this count, $Q$ is the number of pairs of the objective, not the number of edges $E$ of the network. A framework with a spring on every pair is infinitesimally rigid whenever the affine span of its points is all of $\mathbb R^p$~\cite{AsimowRoth1978}. For $p=2$ and points not all on one line, $r=n$, $n_{\rm f}=0$, and $n_{\rm ss}=Q-n=(N-2)(N-3)/2$.
The terminal configurations are therefore infinitesimally rigid, and their frustration lives in this $(N-2)(N-3)/2$ dimensional self-stress space. For collinear or collapsed configurations, we compute $r$ and $q$ explicitly. Infinitesimal rigidity alone does not make the prestressed Hessian positive definite [Eq.~\eqref{eq:split}]~\cite{ConnellyWhiteley1996}.

\subsection{Trace and mean compression}
The absolute scale of the spectrum follows from the trace. From Eq.~\eqref{eq:Kij}, the trace of a pair block is $\operatorname{tr}K_{ij}=2[1+(p-1)(1-d_{ij}^{\rm G}/d_{ij})]$, because the projector along the pair has unit trace and the projector across it has trace $p-1$. Each pair contributes $K_{ij}$ to the diagonal blocks of both its nodes [Eq.~\eqref{eq:Hblock}], so that
\begin{equation}
\operatorname{tr}H=4\sum_{i<j}\left[1+(p-1)\left(1-\frac{d_{ij}^{\rm G}}{d_{ij}}\right)\right],
\label{eq:trace}
\end{equation}
and $\operatorname{tr}H=\operatorname{tr}H_\perp+\operatorname{tr}(\Xi^{\mathsf T}H\Xi)$, where the last term vanishes at stationary points. For $p=2$, the mean eigenvalue over the nonrigid modes at a stationary point is then $2N(N-1)(2-\overline{d^{\rm G}/d})/(2N-3)$, where $\overline{d^{\rm G}/d}$ is the mean of $d^{\rm G}_{ij}/d_{ij}$ over node pairs. The mean eigenvalue equals $\bar\lambda_+$ when all nonrigid eigenvalues are positive, which gives $\chi_{\rm proxy}=\chi$ in that case. It grows as $O(N)$ for an all-pairs framework at fixed $p$, and we therefore do not infer a size-scaling law from the normalized softest curvature alone.

\subsection{Rigid motions and their deflation}
Because every block row of $H$ sums to zero [Eq.~\eqref{eq:Hblock}], translations are null vectors of $H$ everywhere. For the rotation generator $J$ ($90^\circ$ rotation for $p=2$) acting on every node, $H(JX)=J\,\nabla F$, so rotations are zero modes only at stationary points. Let $\Xi$ be the $Np\times q$ matrix whose orthonormal columns span the tangent space of rigid motions ($q=3$ for $p=2$ unless all nodes coincide), $Z$ the matrix whose orthonormal columns span its complement, and $\mathcal P_{\rm rig}=\Xi\Xi^{\mathsf T}$ the projector onto the rigid motions. We deflate the rigid motions by shifting them to a value $\sigma_{\rm rig}$,
\begin{equation}
H_{\rm def} = (I_{Np}-\mathcal P_{\rm rig})\,H\,(I_{Np}-\mathcal P_{\rm rig})+\sigma_{\rm rig}\mathcal P_{\rm rig},
\label{eq:hdef}
\end{equation}
so that the spectrum of $H_{\rm def}$ consists of the spectrum of $H_\perp$ and the $q$-fold eigenvalue $\sigma_{\rm rig}$.
We place $\sigma_{\rm rig}$ above the spectrum, at $10^3$ times the mean diagonal element, check that the top $q$ eigenvalues equal $\sigma_{\rm rig}$, and remove them to obtain the full spectrum of $H_\perp$. Because a large shift can amplify errors in small eigenvalues, we compare with $Z^{\mathsf T}HZ$ computed directly on representative terminal configurations, record eigenpair residuals, and check $q$ against the rank of the rigid-motion generators.

\subsection{Large-scale limit of the Hessian}
As a check on the soft directions, consider a fixed shape $X=cY$ with $c\to\infty$. Then $d_{ij}^{\rm G}/d_{ij}\to0$, $K_{ij}\to2I_p$, and $H\to2(NI_N-\mathbf 1\mathbf 1^{\mathsf T})\otimes I_p$, twice the Laplacian of the complete graph in each Cartesian direction. All nontrivial eigenvalues tend to $2N$ and $\tilde\lambda\to1$, so a stretched configuration has no soft mode at all. Soft directions are thus a property of stationary points with residual compression; we do not use this limit as evidence for high-energy minima.

\subsection{Local quadratic residual}
The residual $B$ of Eq.~\eqref{eq:Bagg} rests on a local quadratic model of the scatter in pair distances induced by a displacement from a minimum. On a fixed slice around a noncolliding minimum $X^\star$ with positive-definite $H_{\perp,\star}$, small displacements give $\delta d_{ij}\simeq\mathbf b_{ij}^{\mathsf T}\delta X$ and $\Delta F\simeq\tfrac12\delta X_\perp^{\mathsf T}H_{\perp,\star}\delta X_\perp$. The Cauchy--Schwarz inequality then gives, within this quadratic model,
\begin{equation}
\bigl(\delta d_{ij}\bigr)^2\le2\,\Delta F\,\kappa_{ij},\qquad \kappa_{ij}=\mathbf b_{ij}^{\mathsf T}ZH_\perp^{-1}Z^{\mathsf T}\mathbf b_{ij},
\label{eq:compliance}
\end{equation}
where the gradient $\mathbf b_{ij}=\partial d_{ij}/\partial X$ has $\mathbf u_{ij}$ in the entries of node $i$, $-\mathbf u_{ij}$ in those of node $j$, and zeros elsewhere; it is orthogonal to rigid motions. The quantity $\kappa_{ij}$ is the pair compliance, the extension of the distance $d_{ij}$ under a unit force dipole on the pair. For a class that belongs to one minimum, $\operatorname{Var}_\gamma d_{ij}\lesssim\langle2\Delta F\kappa_{ij}\rangle_\gamma$, and because the compliance varies between terminal configurations, we average the product rather than multiply the averages. The energy above the minimum satisfies $\Delta F=\tfrac12\mathbf g_\perp^{\mathsf T}H_\perp^{-1}\mathbf g_\perp\le\lVert\mathbf g_\perp\rVert^2/(2\lambda_1)$; it is the decrease of $F$ that a single Newton step would achieve and equals half the square of the Newton decrement of convex optimization~\cite{BoydVandenberghe2004}. The residual is deterministic, set by the initial conditions, and not a thermal fluctuation.

The estimate requires a positive-definite $H_\perp^{(a)}$, which we test by attempting its Cholesky factorization $H_\perp^{(a)}=LL^{\mathsf T}$, with $L$ a lower-triangular matrix with positive diagonal elements: the factorization exists if and only if the symmetric matrix is positive definite~\cite{GolubVanLoan2013}. Terminal configurations that fail this Cholesky test are left out of the average and counted; a network in which they form the majority is marked as one where the quadratic approximation fails. If the observed within-class spread exceeds $B$, the excess points to several geometries in one class, to automorphism images, or to the failure of the quadratic approximation. A nonlinear bound would further require a positive-curvature margin in a neighborhood and control of the Taylor remainder.

We evaluate $B$ in double precision at the stored coordinates, for 20 terminal configurations of each non-road network (every 25th of the 500) and for all 500 of each road network; the pair-distance normalization and $\mathcal I$ use all 500. Of the 63 non-road networks, 54 have $B/\mathcal I<10^{-6}$, as do 103 of the 128 networks when the 65 road networks with $N\le1000$ above the numerical floor are included. In US airports (2010), 14 of the 20 sampled terminal configurations fail the Cholesky test, and the six that pass yield $B/\mathcal I = 8.4$. In power-US-Grid, 13 fail, and the seven that pass give $5.3\times10^{-6}$. We report the two ratios for the retained terminal configurations and leave both network-level convergence tests inconclusive. Across the non-road sample we excluded 77 of $63\times20$ terminal configurations from the quadratic calculation, and across the road sample 19 of $65\times500$. Of the 102 road networks, seven lie at the numerical floor, and the 30 with $N>1000$ were outside the computational coverage. Certification of a strict local minimum requires the additional conditions given below.

\subsection{Diagnostics and a certificate for a local minimum}
For numerical terminal configurations, we record the final $\lVert\nabla F\rVert$, the projected $\lambda_1$, the eigenpair residual, and the smallest pair distance. These diagnose the local state of a sampled terminal configuration, and we distinguish the absence of detected negative modes from a positive-curvature margin well above the numerical error. A sufficient condition for a minimum in a neighborhood uses the restriction $f(\mathbf y)=F(X_{\rm term}+Z_0\mathbf y)$ to a fixed gauge slice transverse to the rigid-motion orbit, with a fixed basis $Z_0$. If all eigenvalues of $\nabla^2f$ are at least $c_0>0$ on a collision-free closed ball of radius $r_0$ and $\lVert\nabla f(\mathbf 0)\rVert<c_0r_0$, the ball contains a unique strict minimum, up to rigid motions. This certificate requires curvature across the entire ball and is separate from a Hessian test at the terminal configuration itself. Evidence for multistability, in turn, requires distinct pair-distance states, each certified as a local minimum of the common objective, together with their repeated visits under the protocol; stationary states with negative curvature are recorded separately as saddle candidates.

\subsection{Load response and physical units}
At a local minimum with positive-definite $H_\perp$, a small load $\mathbf h$ in the nonrigid directions displaces the configuration by $\delta X_\perp=H_\perp^{-1}\mathbf h$ to first order. The compliance $\kappa_{ij}$ of Eq.~\eqref{eq:compliance} is this response to a force dipole. It describes displacements near a single minimum and is distinct from the spread between terminal configurations reached under different initial conditions. With a length unit $\ell_0$ and an energy unit $E_0$, the physical configuration $\ell_0X$ has the energy $E_0F(X)$, and forces and Hessians scale as $E_0/\ell_0$ and $E_0/\ell_0^2$, while $\mathcal I$ and $\tilde\lambda$ are unit-free.
SMACOF iterations imply no physical trajectory.

\section{Worked example of the triangle on a line}
\label{sec:multistab}

The smallest frustrated case fixes what the decomposition can and cannot see. Take $K_3$ with $p=1$ and $d^{\rm G}_{ij}=1$ (Fig.~\ref{fig:k3}).
In each ordering sector, the optimal neighbor spacing is $2/3$, the end-to-end distance $4/3$, and $F_\star=1/3$. Up to translation and reflection, there are three labeled minima, one for each choice of the middle node. Each has the projected Hessian spectrum $(6,6)$, which follows from a short calculation. The three nodes on a line have $Np=3$ coordinates, and the translation is the only continuous rigid motion in one dimension ($q=1$), which leaves $n=Np-q=2$ modes. In one dimension, a pair has no transverse direction, so that its Hessian block reduces to the longitudinal stiffness, $K_{ij}=2$ [Eq.~\eqref{eq:Kij}], whatever its length. Equation~\eqref{eq:Hblock} then gives, in every ordering sector,
\begin{equation}
H=\begin{pmatrix}4&-2&-2\\-2&4&-2\\-2&-2&4\end{pmatrix}=2\bigl(3I_3-\mathbf 1\mathbf 1^{\mathsf T}\bigr),
\label{eq:HK3}
\end{equation}
where $\mathbf 1=(1,1,1)^{\mathsf T}$; this matrix is twice the graph Laplacian of $K_3$. The translation $\mathbf 1$ has the eigenvalue $2(3-3)=0$, and every vector orthogonal to it has the eigenvalue $2\times3=6$. The coordinates $y_1$ and $y_2$ of Fig.~\ref{fig:k3}(a) span this orthogonal plane, so that $H_\perp=6I_2$ at each minimum. The rank of $H$ is thus 2, equal to $n$, so that the configuration has no infinitesimal flex ($n_{\rm f}=0$), and the $Q=3$ springs leave a self-stress space of dimension $n_{\rm ss}=Q-2=1$ (Appendix~\ref{app:tech}). This single self-stress, with the two neighbor springs compressed and the end-to-end spring stretched, carries the residual stress $F_\star=1/3$.
The three minima thus have $D_{\rm spec}=0$ between them and form a single spectral class.

If the initial distribution is invariant under node permutations, the relaxation is equivariant, and almost every trajectory ends in one of the three minima, each occupied with probability $1/3$. Every labeled pair then has $\langle d\rangle=8/9$ and $\operatorname{Var}d=8/81$, so $\mathcal I=1/8$, with $\mathcal I_{\rm between}=0$ and $\mathcal I_{\rm within}=1/8$ for the spectral partition.
The spread between exact minima can thus sit entirely in the within-class term, and $B=0$ at exact minima.

\end{CJK*}

\bibliography{NESL}
\end{document}